\documentclass[11pt,a4paper]{article}
\DeclareUnicodeCharacter{2212}{\textminus}
\usepackage{jheppub}
\usepackage{enumitem}
\usepackage{booktabs}
\usepackage{microtype}
\usepackage{amsfonts}
\usepackage{mathrsfs}
\usepackage{amssymb}
\usepackage{amsmath}
\usepackage{braket}
\usepackage{hyperref}
\usepackage{xcolor}
\usepackage{cases}
\usepackage{tikz}
\usepackage{bm}
\usepackage{physics}
\usepackage{mathtools}
\usetikzlibrary{
arrows.meta,
decorations.pathreplacing,
decorations.markings,
decorations.pathmorphing,
calc
}

\newcommand{\D}{\mathcal{D}}

\renewcommand{\Tr}{\text{Tr}}

\newcommand{\U}{\mathrm{U}}
\renewcommand{\O}{\mathrm{O}}

\renewcommand{\i}{\text{i}}
\renewcommand{\d}{\mathrm{d}}

\usepackage[normalem]{ulem}

\title{Defect Partition Functions in Rotating Thermal Ensembles: Large Spin and the Surface Euler Anomaly}
\author[a]{Yu Nakayama,}
\author[b]{Soichiro Shimamori}

\affiliation[a]{Yukawa Institute for Theoretical Physics, Kyoto University, Kitashirakawa Oiwakecho, Sakyo-ku, Kyoto 606-8502 Japan}
\affiliation[b]{SISSA, Via Bonomea 265, 34136 Trieste, Italy}

\preprint{YITP-26-174, SISSA\,27/2026/FISI}

\abstract{
We introduce the defect partition function as a thermodynamic probe of defects in conformal field theories. It is a thermal trace over the full Hilbert space of the coupled bulk--defect system, with independent angular potentials for rotations parallel and transverse to the defect. Using hydrostatic effective field theory, we explain why the leading transverse light-cone pole in the logarithm of the defect partition function is insensitive to the defect. It comes from the pressure of the ambient fluid moving close to the speed of light near the great circle farthest from the defect. When the parallel and transverse angular velocities approach their bounds together, we identify a semiclassical regime of the defect spectrum. In four dimensions, we also find a spectral formula that relates the surface Euler
anomaly $b$ to the defect partition function, recovering the defect's response to intrinsic curvature from a thermal trace in which the defect wraps a torus. We verify the formula for a free-scalar monodromy defect and a holographic probe brane.
}

\begin{document}
\maketitle
\flushbottom

\section{Introduction and summary}

By studying the asymptotics of a partition function, one can learn about how the microscopic quantum states of a system organize into the macroscopic physics of that system. In particular, the temperature and chemical potentials of a system dictate which states of the system contribute most to its partition function. Thus, by varying these parameters, one can study different types of collective behavior within the same theory. A familiar example is the Cardy formula in unitary two-dimensional conformal field theory (CFT). Modular invariance determines the leading high-temperature behavior of the partition function in terms of the central charge, thereby fixing the leading growth of the high-energy density of states~\cite{Cardy:1986ie}.\footnote{In two dimensions the same central charge fixes the vacuum energy on  a circle~\cite{Bloete:1986qm,Affleck:1986bv}. Modular invariance also controls the range of Cardy growth at large central charge when the light spectrum is sparse~\cite{Hartman:2014oaa}.} The relationship between thermodynamics and the spectral data of a CFT has also been generalized to higher dimensions using the thermal effective field theory approach. The generating functional of equilibrium states is a local expansion in terms of the background fields and their derivatives, for short-ranged static correlations, as described in~\cite{Banerjee:2012iz,Jensen:2012jh}. For the case of the sphere, this expansion allows one to determine the asymptotic density of states as a function of the scaling dimension and spin, as done in~\cite{Benjamin:2023qsc,Allameh:2024qqp}.

Another important example is provided by rotating ensembles. Angular chemical potentials allow us to explore states with large angular momentum. For a CFT on a sphere, as one approaches the rotational speed-of-light bound, the energy cost of carrying angular momentum in the rotating frame decreases. Thus, states with large angular momentum can be substantial contributors to the partition function even at fixed temperature.\footnote{In holographic theories, the connection to semiclassical physics is explicit. Rotating AdS black holes realize the angular ensemble on the boundary sphere~\cite{Hawking:1998kw,Hawking:1999dp}, and equilibrium fluid mechanics reproduces their thermodynamics in the large black-hole limit~\cite{Bhattacharyya:2007vs}. The grey-galaxy proposal exhibits a further possibility, in which a black hole coexists with an extended rotating gas carrying a macroscopic fraction of the total angular momentum~\cite{Kim:2023sig,Bajaj:2024utv}.} On the sphere without a defect, the singularities as one or more angular velocities approach their bounds encode the entropy at large spin~\cite{Anand:2025mfh}. A pp-wave description gives access to the spectrum in the same limit~\cite{Komargodski:2026ain}.

A further question is how these collective regimes change when the theory is modified along a lower-dimensional subspace.  In the context of boundary CFT, for example, the two-point function of the bulk fields can be expanded in terms of the boundary conformal families~\cite{Cardy:1984bb,McAvity:1995zd,Liendo:2012hy}. For higher codimension the position dependence of the scalar bulk one-point functions is fixed by the conformal symmetry~\cite{Gadde:2016fbj}. The bulk two-point functions can be expanded in terms of defect families~\cite{Billo:2016cpy}. Local defect operators are specified by their scaling dimensions and their spins under the rotations parallel to the defect and transverse to the defect~\cite{Billo:2016cpy,Lauria:2018klo}. At finite temperature a defect wrapping the thermal circle possesses its own thermal one-point functions~\cite{Barrat:2024aoa,Li:2026udh,Artico:2026rye}. In the ambient CFT the thermal bootstrap can be used to relate the bulk two-point functions to the thermal one-point functions~\cite{Iliesiu:2018fao}.

In this paper, we introduce the \emph{defect partition function} $\mathcal{Z}_{\D}$, a generating function that keeps track of the scaling dimensions and angular momenta of defect local operators. For a surface defect in four dimensions, on which we focus, it takes the form
\begin{align}\label{eq:intro-defect-character}
    \mathcal{Z}_{\D}(\beta,\Omega_\parallel,\Omega_\perp)
\coloneqq
\Tr_{\mathcal H_{\D}}
e^{-\beta(D-\Omega_\parallel J_\parallel
                  -\Omega_\perp J_\perp)} \, . 
\end{align}
Here $D$ is the dilatation operator, while $J_\parallel$ and $J_\perp$ generate rotations parallel and transverse to the defect. The parameter $\beta$ is the inverse temperature, and $\Omega_\parallel$ and $\Omega_\perp$ are the corresponding angular  chemical potentials. We set the radius of the spatial sphere to unity. The trace is taken over the Hilbert space $\mathcal H_{\D}$ of the coupled bulk--defect system. Since $D$ annihilates the defect vacuum, the vacuum contributes $1$ to $\mathcal{Z}_{\D}$.\footnote{A supersymmetric surface operator appears in the four-dimensional superconformal index~\cite{Nakayama:2011pa}, and the surface-defect Schur index is a chiral-algebra module character~\cite{Cordova:2017mhb}. In these indices, the bosonic and fermionic contributions of a long supermultiplet cancel. In contrast, our defect partition function~\eqref{eq:intro-defect-character} counts every state in $\mathcal H_{\D}$ with its ordinary Boltzmann weight, so no such cancellation occurs.} A detailed definition of $\mathcal{Z}_{\D}$ and our conventions will be given in section~\ref{sec:defect-character}. This leads us to the central question of this paper: what information about defect dynamics is encoded in the defect partition function~$\mathcal{Z}_{\D}$, and how can we extract it by taking various limits?

We use different limits of the defect partition function to study two complementary aspects of defect dynamics: its semiclassical behavior at large angular momentum and its surface Euler anomaly.

First, we study the \emph{transverse light-cone limit} $\eta\coloneqq1-\Omega_\perp\to0^+$ at fixed $\beta$ and $|\Omega_\parallel|<1$. For a free complex scalar with a regular monodromy defect $\D_v$~\cite{Giombi:2021uae,Bianchi:2021snj}, we obtain directly from the spectrum
\begin{align}\label{eq:intro-transverse-residue}
\begin{aligned}
    \log\mathcal{Z}_{\D_v}(\beta,\Omega_\parallel,1-\eta)
    &= \frac{R(\beta,\Omega_\parallel)}{\eta}+O(1) \, ,\\
R(\beta,\Omega_\parallel)
&= \frac{1}{\beta}\sum_{m=1}^{\infty}
\frac{1}{m^2\bigl[\cosh(m\beta)
                        -\cosh(m\beta\Omega_\parallel)\bigr]} \, .
\end{aligned}
\end{align}
The residue $R(\beta,\Omega_\parallel)$ is independent of $v$ and coincides with its value in the defect-free theory for every $\beta>0$.
We show that, at leading order in the hydrostatic effective field theory (EFT), the pole comes from the pressure of the rapidly rotating ambient fluid in a thin tube around the great circle \emph{farthest} from the defect.\footnote{Our picture based on hydrodynamics is consistent with the defect light-cone bootstrap~\cite{Lemos:2017vnx}. We discuss this connection in detail in section~\ref{sec:semiclassical_dynamics_defect-character}.}

We next take the double light-cone limit, in which $\varepsilon\coloneqq1-\Omega_\parallel$ and $\eta$ go to zero at fixed $\beta$ and fixed ratio $\varepsilon/\eta$. The local temperature now diverges throughout the sphere, including on the defect. In this geometry the bulk pressure term contains a mixed pole of order $1/(\varepsilon\eta)$ as well as single poles in $\varepsilon$ and $\eta$. The defect local pressure contributes only to the parallel pole of order $1/\varepsilon$. In the free monodromy theory, we can take this angular limit directly in the exact partition function at any $\beta>0$, and we obtain 
\begin{align}\label{eq:intro-double-light-cone}
    \log\mathcal{Z}_{\D_v}(\beta,1-\varepsilon,1-\eta)
= \frac{F_0(\beta)}{\varepsilon\eta}
+ \frac{A(\beta,v)}{\varepsilon}
+ \frac{B(\beta)}{\eta}
      + O(1) \, ,
\end{align}
where
\begin{align}
\begin{aligned}
F_0(\beta)
    = \frac{1}{\beta^2}\sum_{m=1}^{\infty}
       \frac{1}{m^3\sinh(m\beta)} \, ,\quad 
A(\beta,v)
= \frac{1}{2\beta}\sum_{m=1}^{\infty}
       \frac{\cosh[(1-2v)m\beta]}{m^2\sinh^2(m\beta)} \, ,
    \quad B(\beta)=A(\beta,0) \, .
\end{aligned}
\end{align}
Both $F_0(\beta)$ and $B(\beta)$ coincide with their defect-free values. At the orders shown, all monodromy information appears in the parallel residue $A(\beta,v)$.

At leading hydrostatic order, the ambient pressure gives the same mixed pole with and without the surface defect. In $\log(\mathcal Z_{\D}/\mathcal Z_0)$, the ambient pressure cancels, leaving the parallel pole from the defect pressure. The mixed pole also selects a semiclassical sector in which both angular momenta grow with vanishing relative fluctuations. Typical states in this sector satisfy
\begin{align}
    \widehat{\Delta}\simeq J_\parallel+J_\perp \, .
\end{align}

Second, we turn to the high-temperature limit of the same partition function $\mathcal{Z}_{\D}$ and show how to extract the surface Euler anomaly. For a surface defect, the leading thermal entropy can vary independently of $b$, the coefficient of the intrinsic curvature term in the defect Weyl anomaly~\cite{Jensen:2018rxu}.\footnote{The anomaly can also be studied through the logarithmic divergence of a holographic surface observable~\cite{Graham:1999pm} or, for supersymmetric defects with the R-symmetry, by anomaly matching and $b$-extremization~\cite{Wang:2020xkc}.} We show that $b$ can be extracted from the angular dependence of a subleading term in $\log(\mathcal{Z}_{\D}/\mathcal{Z}_0)$, in analogy with the thermal determination of the bulk Euler
anomaly~\cite{Advant:2026cqt}.\footnote{Very recently, for even-dimensional bulk CFTs, the relations in the high-temperature expansion have also been organized into cyclic sum rules~\cite{Advant:2026zft}.}

We turn on only the angular velocity along the defect, $\Omega_\parallel=\omega$, and subtract the contribution of the
theory without the defect by defining
\begin{align}
W_{\D}(\beta,\omega)
\coloneqq
    \log\frac{\mathcal{Z}_{\D}(\beta,\omega,0)}
              {\mathcal{Z}_0(\beta,\omega,0)} \, .
\end{align}
Let $f_{\D,1}(\omega)$ denote the coefficient of the term linear in $\beta$ in the high-temperature expansion of $W_{\D}$ at fixed $|\omega|<1$. For a defect invariant under reflection along the spatial circle, and assuming a local thermal description at this order, we find
\begin{align}\label{eq:intro-surface-anomaly}
f_{\D,1}(\omega)
= -\frac{b}{12}
      + C_{\D}\,\frac{1+\omega^2}{1-\omega^2} \, ,
\end{align}
where $C_{\D}$ is a theory-dependent thermal coefficient. This allows us to separate $b$ from the undetermined thermal coefficient $C_\D$:
\begin{align}\label{eq:intro-b-extraction}
b = -12\left[f_{\D,1}(0)
        -\frac14 f_{\D,1}''(0)\right] \, .
\end{align}
Comparing the ultraviolet (UV) and infrared (IR) defect partition functions can thus reveal which changes in the spectrum account for the decrease in $b$ along a defect renormalization group (RG) flow. We check \eqref{eq:intro-b-extraction} by reproducing the known values of $b$ for a regular monodromy defect in a free complex scalar theory~\cite{Bianchi:2021snj} and for a holographic surface defect
dual to a probe brane~\cite{Jensen:2018rxu}. When the spectral formula applies at both endpoints of a defect RG flow, the $b$-theorem\footnote{For related work on defect RG monotonicity in other dimensions and codimensions, see~\cite{Gaiotto:2014gha,Kobayashi:2018lil, Cuomo:2021rkm,Wang:2021mdq,Nishioka:2021uef, Sato:2021eqo, Casini:2022bsu, Casini:2023kyj}.} of Jensen and O'Bannon~\cite{Jensen:2015swa} gives an inequality between the high-temperature coefficients of the UV and IR defect partition functions.

This paper is structured as follows. In section~\ref{sec:defect-character}, we define the defect partition function and compute it for a monodromy defect. Sections~\ref{sec:semiclassical_dynamics_defect-character} and~\ref{sec:double-light-cone} use hydrodynamics to study the transverse and double light-cone limits and the large-spin regimes they select. In section~\ref{sec:surface-euler-anomaly}, we derive the spectral
formula for the surface Euler anomaly and test it in two examples. We conclude with open questions. Appendix~\ref{app:two-derivative-defect-terms} classifies the two-derivative terms on the defect circle. Appendix~\ref{app:thermal-trace-bound} relates a thermal trace
inequality to the defect $b$-theorem.

\section{Defect partition function}
\label{sec:defect-character}

In this section, we use defect radial quantization~\cite{Billo:2016cpy, Lauria:2017wav} to construct the defect partition function \eqref{eq:intro-defect-character} from local operators on a conformal surface defect. A local defect operator inserted on the defect prepares a state on $S^3$, with the defect along a great circle. We use this state--operator correspondence to define the defect partition function $\mathcal{Z}_{\D}$.

\subsection{Radial quantization and defect quantum numbers}
\label{sec:defect-radial-quantization}

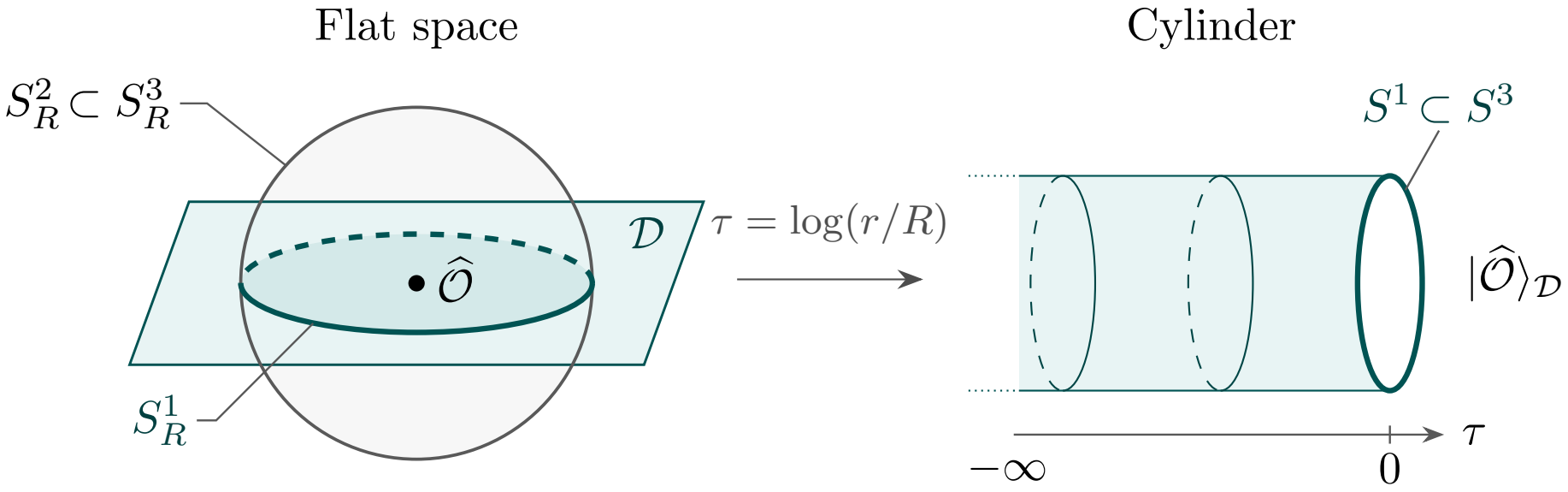
\begin{figure}[t]
\centering
\begin{tikzpicture}[
x=1cm,y=1cm,>=Stealth,
every node/.style={font=\small},
sheet/.style={fill=teal!9,draw=teal!65!black,line width=.55pt},
ring/.style={draw=teal!65!black,line width=1.2pt},
edge/.style={draw=black!65,line width=.7pt},
guide/.style={draw=black!65,line width=.45pt}
]
\node at (0,1.97) {Flat space};
\node at (6.15,1.97) {Cylinder};

\fill[black!3] (0,0) circle[radius=1.36];
\path[sheet] (-2.22,-.63)--(1.76,-.63)--(2.22,.63)--(-1.76,.63)--cycle;
\fill[teal!17] (0,0) ellipse[x radius=1.36,y radius=.38];
\draw[edge] (0,0) circle[radius=1.36];
\draw[ring,dashed] (1.36,0) arc[start angle=0,end angle=180,
x radius=1.36,y radius=.38];
\draw[ring] (-1.36,0) arc[start angle=180,end angle=360,
x radius=1.36,y radius=.38];
\fill (0,0) circle[radius=1.8pt];
\node[above,inner sep=1.5pt] at (0.3,-0.2) {$\widehat{\mathcal O}$};
\node[text=teal!50!black] at (1.78,.39) {$\D$};
\draw[guide] (-1.01,.91)--(-1.62,1.39)--(-1.83,1.39);
  \node[anchor=east,inner sep=1.5pt] at (-1.83,1.39) {$S_R^2\!\subset S_R^3$};
\draw[guide] (-.80,-.31)--(-1.55,-1.06)--(-1.70,-1.06);
\node[anchor=east,inner sep=1.5pt,text=teal!50!black] at (-1.70,-1.06) {$S_R^1$};

\draw[-{Stealth[length=2.0mm]},black!70] (2.48,.03)--(3.92,.03)
node[midway,above=4pt,font=\footnotesize] {$\tau=\log(r/R)$};

\fill[teal!9] (4.66,-.83) rectangle (7.53,.83);
\draw[teal!65!black] (4.66,.83)--(7.53,.83) (4.66,-.83)--(7.53,-.83);
\draw[teal!65!black,densely dotted] (4.27,.83)--(4.66,.83)
(4.27,-.83)--(4.66,-.83);
\foreach \u in {5.00,6.22}{
\draw[teal!55!black,dashed] (\u,.83) arc[start angle=90,end angle=270,
x radius=.25,y radius=.83];
\draw[teal!55!black] (\u,-.83) arc[start angle=-90,end angle=90,
x radius=.25,y radius=.83];
}
\filldraw[fill=white,ring] (7.53,0) ellipse[x radius=.25,y radius=.83];
\draw[guide] (7.65,.72)--(7.91,1.18);
\node[anchor=south,inner sep=1.5pt,text=teal!50!black] at (7.91,1.18)
     {$S^1\!\subset S^3$};
\draw[guide,-{Stealth[length=1.7mm]}] (4.62,-1.17)--(7.95,-1.17)
node[right] {$\tau$};
\draw[guide] (7.53,-1.10)--(7.53,-1.24);
\node[below,inner sep=2pt] at (7.53,-1.24) {$0$};
\node[below,inner sep=2pt,anchor=north west] at (4.18,-1.24) {$-\infty$};
\node[above,inner sep=1.5pt] at (8.5,-0.2) {$\lvert\widehat{\mathcal O}\rangle_\D$};
\end{tikzpicture}
\caption{Radial quantization with a planar surface defect. Left: The plane $x^4=0$ cuts the quantization sphere $S^3_R$ into an $S^2_R$ and leaves the entire defect disk untouched. The boundary of the defect disk is the highlighted great circle $S^1_R$. Right: Only the defect worldvolume is shown. The circles are the intersections of the defect with the successive spatial $S^3$ slices. The final ket is defined on the Hilbert space associated to full $S^3$ at $\tau=0$.}
\label{fig:defect-radial-map}
\end{figure}

We consider a four-dimensional unitary CFT\footnote{We work in Euclidean signature.} with a planar conformal surface defect $\D$ at $x^3=x^4=0$. We choose the origin on the defect and quantize on spheres around the origin~\cite{Billo:2016cpy,Lauria:2017wav}. Each sphere $S^3_r$ of radius $r$ intersects the defect along the great circle
\begin{align}
    S^1_r=\D\cap S^3_r
    =\bigl\{(x^1)^2+(x^2)^2=r^2,\quad x^3=x^4=0\bigr\}\, .
\end{align}
Inserting a local defect operator $\widehat{\mathcal O}(0)$ at the origin, we do the paht integral over the ball $B^4_R$ with fields fixed on $S^3_R$. This prepares the ket $\lvert\widehat{\mathcal O}\rangle_{\D}\in\mathcal H_{\D}$ on the radial time slice $r=R$ where $\mathcal H_{\D}$ is the Hilbert space of the coupled bulk--defect system on $S^3_R$ with the defect on $S^1_R$. Inserting the defect identity gives the defect vacuum $\lvert 0\rangle_{\D}$. 

The cylinder description reveals the quantum numbers of this state. We introduce radial time $\tau\coloneqq \log(r/R)$ so that
\begin{align}\label{eq:radial-weyl-map}
\d s^2_{\rm flat}=\d r^2+r^2\d\Omega_3^2
    =r^2\bigl(\d\tau^2+\d\Omega_3^2\bigr) \, .
\end{align}
Weyl scaling maps this metric to the unit cylinder $\mathbb R_\tau\times S^3$ with the defect on $\mathbb R_\tau\times S^1$. The inside of the ball corresponds to $\tau<0$. The incoming state at $\tau\to-\infty$ is specified by the insertion at $r=0$ and its ket on the slice $\tau=0$ is prepared by the path integral (see figure~\ref{fig:defect-radial-map}). 

The dilatation $r\mapsto e^\lambda r$ corresponds to time translation $\tau\mapsto\tau+\lambda$ on the cylinder. The generator of the dilatation $D$ therefore measures the cylinder energy of the state above the defect vacuum for which $D\lvert 0\rangle_{\D}=0$. In the ambient theory this is the positive-energy cylinder representation of the conformal group~\cite{Luscher:1974ez,Mack:1975je}. The planar defect also preserves rotations in the $(x^1,x^2)$ plane and we assume that it preserves rotations in the transverse $(x^3,x^4)$ plane. These rotations are generated by $J_\parallel=M_{12}$ and $J_\perp=M_{34}$, respectively. The first rotation moves points along the defect plane. The second rotates the normal plane at each point of the defect with the insertion point remaining fixed. Under this rotation, a local operator can transform nontrivially.

In radial quantization, unitarity makes $D$, $J_\parallel$, and $J_\perp$ Hermitian. The two rotations commute with each other and preserve each eigenspace of $D$, so we can choose a basis of defect states with quantum numbers $(\widehat\Delta,j,s)$. We denote the corresponding local operators by $\widehat{\mathcal O}_{\widehat\Delta,j,s}$, with
\begin{align}
\begin{aligned}
    D\left|\widehat{\mathcal O}_{\widehat\Delta,j,s}\right\rangle_{\D}
    = \widehat\Delta\,
       \left|\widehat{\mathcal O}_{\widehat\Delta,j,s}\right\rangle_{\D}\, , \quad 
    J_\parallel\left|\widehat{\mathcal O}_{\widehat\Delta,j,s}\right\rangle_{\D}
    = j\,\left|\widehat{\mathcal O}_{\widehat\Delta,j,s}\right\rangle_{\D}\, , \quad 
    J_\perp\left|\widehat{\mathcal O}_{\widehat\Delta,j,s}\right\rangle_{\D}
    = s\,\left|\widehat{\mathcal O}_{\widehat\Delta,j,s}\right\rangle_{\D}\, . 
\end{aligned}
\end{align}

\subsection{From defect operators to the partition function}

To form the thermal trace, we take a Euclidean time interval of length $\beta$, the inverse temperature, and identify its two ends, i.e. $\tau\sim\tau+\beta$. At zero angular velocity, the resulting geometry is $S^1_\beta\times S^3$. The surface defect wraps $S^1_\beta\times S^1$, where the first factor is the thermal circle and the second is the great circle in the spatial $S^3$ described in the previous subsection.

On this thermal background, we introduce angular velocities $\Omega_\parallel$ and $\Omega_\perp$ as chemical potentials for $J_\parallel$ and $J_\perp$, respectively. In the Euclidean description, these potentials twist the identification around the thermal circle by the corresponding rotations. A state with quantum numbers $(\widehat\Delta,j,s)$ then contributes the Boltzmann weight $e^{-\beta(\widehat\Delta-\Omega_\parallel j-\Omega_\perp s)}$.

We write $N_{\D}(\widehat\Delta,j,s)$ for the degeneracy of states with quantum numbers $(\widehat\Delta,j,s)$. The spectral representation of the defect partition function is obtained by summing up their Boltzmann weights,
\begin{align}\label{eq:defect-character-spectrum}
\begin{aligned}
    \mathcal{Z}_{\D}(\beta,\Omega_\parallel,\Omega_\perp)
&\coloneqq
\Tr_{\mathcal H_{\D}}
e^{-\beta(D-\Omega_\parallel J_\parallel
                  -\Omega_\perp J_\perp)} \\
&= \sum_{\widehat\Delta,j,s}
      N_{\D}(\widehat\Delta,j,s)\,
      e^{-\beta(\widehat\Delta-\Omega_\parallel j-\Omega_\perp s)} \, . 
\end{aligned}
\end{align}
We can organize this sum into contributions from each global conformal family. To this end, let us consider a defect primary $\widehat{\mathcal O}_{\widehat\Delta,j,s}$ and its descendants under translations along the defect. The two translation generators along the defect, $P_+$ and $P_-$, each raise the scaling dimension by one and carry parallel spin $+1$ and $-1$, respectively. Both leave the transverse spin unchanged. Acting with $P_+^{n_+}P_-^{n_-}$ therefore gives a descendant with quantum numbers
\begin{align}
    \bigl(\widehat\Delta+n_++n_-,\,j+n_+-n_-,\,s\bigr)\, , 
    \quad n_+,n_-\in\mathbb Z_{\geq 0} \, . 
\end{align}
For a family with no null descendants, the usual conformal-character construction~\cite{Dolan:2005wy} gives its contribution by summing over $n_+$ and $n_-$,
\begin{align}\label{eq:defect-family-character}
\begin{aligned}
\chi_{\widehat\Delta,j,s}
&= e^{-\beta(\widehat\Delta-\Omega_\parallel j-\Omega_\perp s)}
\sum_{n_+,n_-\geq 0}
e^{-\beta[(1-\Omega_\parallel)n_+
+(1+\Omega_\parallel)n_-]}
\\
&= \frac{e^{-\beta(\widehat\Delta-\Omega_\parallel j-\Omega_\perp s)}}
{\bigl(1-e^{-\beta(1-\Omega_\parallel)}\bigr)
\bigl(1-e^{-\beta(1+\Omega_\parallel)}\bigr)} .
\end{aligned}
\end{align}
The partition function is the sum of these family characters, each weighted by the multiplicity of its primary,
\begin{align}
    \mathcal{Z}_{\D}(\beta,\Omega_\parallel,\Omega_\perp)
=
\sum_{\widehat\Delta,j,s}
      \widetilde{N}_{\D}(\widehat\Delta,j,s) \chi_{\widehat\Delta,j,s}\, , 
\end{align}
where $(\widehat\Delta,j,s)$ runs only over defect primary states, and $\widetilde{N}_{\D}(\widehat\Delta,j,s)$ is the degeneracy of conformal families with $(\widehat\Delta,j,s)$. A short family enters this sum with its null states removed.\footnote{In our case, the defect conformal algebra contains two commuting copies of $\mathfrak{sl}(2)$ whose generators are $P_+$ and $P_-$ and their conjugates, and $J_\perp$ commutes with both of them~\cite{Billo:2016cpy}. Unitarity imposes $\widehat\Delta\geq|j|$ and no bound on~$s$. A null descendant is possible only when $\widehat\Delta=|j|$. At that value $P_+$ (for $j=-\widehat\Delta$) or $P_-$ (for $j=\widehat\Delta$) annihilates the primary. The corresponding factor in \eqref{eq:defect-family-character} must then be omitted. This occurs only for the identity family in the free monodromy example below.} The identity contributes one to the partition function. 

One can see the difference between the two rotations directly in $\chi_{\widehat\Delta,j,s}$. Holding $\beta$ fixed and $|\Omega_\parallel|<1$, we can take the limit $\Omega_\perp\to1^-$ in each family separately without encountering a pole. The transverse pole of $\log\mathcal{Z}_{\D}$ is a property of the sum over arbitrarily large transverse spins. The hydrodynamic derivation for a rapidly rotating ambient fluid appears in section~\ref{sec:semiclassical_dynamics_defect-character}.

\subsection{Example: a monodromy surface defect in a free complex scalar theory}

To directly evaluate the defect partition function as a sum over families, we need their spectrum. The following example is simple enough that this spectrum is known explicitly.
We consider a free complex scalar in four dimensions with a regular monodromy surface defect $\D_v$~\cite{Bianchi:2021snj}.\footnote{A familiar interacting example is the twist line of the three-dimensional Ising model, whose spectrum has been studied on the lattice and by bootstrap methods~\cite{Billo:2013jda,Gaiotto:2013nva}. In $4-\epsilon$ dimensions, multiplet recombination~\cite{Rychkov:2015naa} gives another way to study the spectrum of local operators on this defect~\cite{Yamaguchi:2016pbj}. The Wilson--Fisher $\O(N)$ model also admits a perturbative treatment of the monodromy spectrum~\cite{Soderberg:2017oaa,Giombi:2021uae}.}

Let $x=(x^1,x^2)$ denote the coordinates along the defect, and let $(\rho,\varphi)$ be polar coordinates in the transverse plane. The monodromy defect is defined by requiring the complex scalar field $\Phi$ to acquire a phase when it is taken once around the defect:
\begin{align}\label{eq:scalar-monodromy-condition}
\Phi(x,\rho,\varphi+2\pi)
    = e^{2\pi\i v}\,\Phi(x,\rho,\varphi) \, ,
    \quad 0<v<1 \, . 
\end{align}
A mode with angular dependence $e^{\i s\varphi}$ therefore has transverse spin $s\in\mathbb Z+v$. The conjugate field
$\Phi^\dagger$ acquires the opposite phase and has $s\in\mathbb Z-v$.

The defect one-particle spectrum are determined by the bulk free equation of motion. Close to the defect, a mode of transverse spin $s$ has two possible radial behaviors $\rho^{\pm|s|}$. The regular monodromy defect selects $\rho^{|s|}$.\footnote{For sufficiently small $|s|$, alternative conformal boundary conditions admit the singular branch and change the dimensions of the corresponding primaries~\cite{Giombi:2021uae,Bianchi:2021snj}. More generally, the allowed line and surface defects are much more constrained by the free bulk equation of motion~\cite{Lauria:2020emq}.} Because $\Phi$ scales as dimension one, the coefficient of this term is a defect primary of dimension $\widehat\Delta_s=1+|s|$ and parallel spin $j=0$. Its parallel descendants have dimension $1+|s|+n_++n_-$ and parallel spin $n_+-n_-$ with $n_+,n_-\geq0$. These families comprise the one-particle spectrum.

Let $\mathcal H_{\D_v}^{(1)}\subset\mathcal H_{\D_v}$ be the subspace spanned by states obtained by acting with a one-particle creation operator on the defect vacuum. We can then define the single-particle partition function $z_v$ by restricting the trace in \eqref{eq:intro-defect-character} to this subspace,
\begin{align}\label{eq:monodromy-one-particle-definition}
z_v(\beta,\Omega_\parallel,\Omega_\perp)
\coloneqq
\Tr_{\mathcal H_{\D_v}^{(1)}}
    e^{-\beta(D-\Omega_\parallel J_\parallel-\Omega_\perp J_\perp)} \, .
\end{align}
The one-particle families of $\Phi$ and $\Phi^\dagger$ possess transverse spins $s\in\mathbb Z+v$ and $s\in\mathbb Z-v$, respectively. Summing the family character \eqref{eq:defect-family-character} over these two towers, we obtain
\begin{align}\label{eq:monodromy-one-particle}
z_v(\beta,\Omega_\parallel,\Omega_\perp)
=
\sum_{s\in\mathbb Z+v}\chi_{1+|s|,0,s}
    + \sum_{s\in\mathbb Z-v}\chi_{1+|s|,0,s} \, .
\end{align}
Summing the resulting geometric series gives
\begin{align}\label{eq:monodromy-one-particle-closed}
z_v(\beta,\Omega_\parallel,\Omega_\perp)
=
\frac{e^{-\beta}}
{\bigl(1-e^{-\beta(1-\Omega_\parallel)}\bigr)
\bigl(1-e^{-\beta(1+\Omega_\parallel)}\bigr)}
\sum_{\sigma=\pm1}
\frac{e^{-v x_\sigma}+e^{-(1-v)x_\sigma}}
         {1-e^{-x_\sigma}} \, , \quad 
    x_\sigma \coloneqq \beta(1-\sigma\Omega_\perp) \, . 
\end{align}
The prefactor counts parallel descendants, while the sum contains all the dependence on the monodromy $v$.

We can now pass from the single-particle partition function $z_v$ to the full defect partition function $\mathcal{Z}_{\D_v}$. In the free scalar theory, each one-particle mode can be occupied by any number of bosons. Summing up these occupation numbers gives the plethystic exponential of $z_v$~\cite{Feng:2007ur},
\begin{align}\label{eq:monodromy-full-character}
    \mathcal{Z}_{\D_v}(\beta,\Omega_\parallel,\Omega_\perp)
=
    \exp\!\left[
        \sum_{m=1}^{\infty}\frac{1}{m}\,
z_v(m\beta,\Omega_\parallel,\Omega_\perp)
    \right] \, .
\end{align}
In section~\ref{sec:surface-euler-anomaly}, we use the high-temperature expansion of $\log(\mathcal{Z}_{\D}/\mathcal{Z}_0)$ to extract the surface Euler anomaly coefficient $b$ for particular two examples, including the monodromy defect $\D_v$ considered here.

\paragraph{Transverse light-cone limit.}
We first take $\Omega_\perp=1-\eta\to1^-$ at fixed $\beta>0$ and $|\Omega_\parallel|<1$. In \eqref{eq:monodromy-one-particle-closed}, $x_+=\beta\eta$ tends to zero and $x_-\to2\beta$. The summand in \eqref{eq:monodromy-one-particle-closed} has the following expansion
\begin{align}
\frac{e^{-v x}+e^{-(1-v)x}}{1-e^{-x}}
    = \frac{2}{x}+O(x) \qquad (x\to0^+) \, .
\end{align}
Substituting this expansion into the plethystic sum \eqref{eq:monodromy-full-character} gives rise to
\begin{align}\label{eq:monodromy-transverse-residue}
\begin{aligned}
    \log\mathcal{Z}_{\D_v}(\beta,\Omega_\parallel,1-\eta)
    &= \frac{R(\beta,\Omega_\parallel)}{\eta}+O(1) \, ,\\
R(\beta,\Omega_\parallel)
&= \frac{1}{\beta}\sum_{m=1}^{\infty}
\frac{1}{m^2[\cosh(m\beta)-\cosh(m\beta\Omega_\parallel)]}
       \, .
\end{aligned}
\end{align}
The residue is independent of the monodromy parameter $v$ and equals its defect-free value at $v=0$.

\paragraph{Double light-cone limit.}
We next take $\varepsilon=1-\Omega_\parallel$ and $\eta$ to zero at fixed $\beta$ and fixed positive ratio $\varepsilon/\eta$. Expanding the plethystic sum \eqref{eq:monodromy-full-character} gives
\begin{align}\label{eq:monodromy-double-light-cone}
    \log\mathcal{Z}_{\D_v}(\beta,1-\varepsilon,1-\eta)
= \frac{F_0(\beta)}{\varepsilon\eta}
+ \frac{A(\beta,v)}{\varepsilon}
+ \frac{B(\beta)}{\eta}
      + O(1) \, ,
\end{align}
where
\begin{align}\label{eq:monodromy-pole-coefficients}
\begin{aligned}
F_0(\beta)
    = \frac{1}{\beta^2}\sum_{m=1}^{\infty}
       \frac{1}{m^3\sinh(m\beta)} \, ,\quad 
A(\beta,v)
= \frac{1}{2\beta}\sum_{m=1}^{\infty}
       \frac{\cosh[(1-2v)m\beta]}{m^2\sinh^2(m\beta)} \, ,
    \quad B(\beta)=A(\beta,0) \, .
\end{aligned}
\end{align}
The mixed and transverse terms follow from expanding~$R(\beta,1-\varepsilon)/\eta$ and do not depend on $v$. The defect dependence appears only in the parallel residue $A(\beta,v)$.

\section{The transverse light-cone limit}
\label{sec:semiclassical_dynamics_defect-character}

For the regular monodromy defect, the exactly known spectrum gives the defect-independent transverse residue \eqref{eq:monodromy-transverse-residue} for every $\beta>0$. To what extent is this result a consequence of the thermodynamics of a general surface defect? To answer this, we calculate the leading high-temperature contribution to the residue. We first take $\beta\to0$ at fixed $|\Omega_\parallel|,|\Omega_\perp|<1$, and then take $\Omega_\perp\to1^-$ in the pressure term. We make the following assumptions.
\begin{enumerate}[label=(\roman*)]
\item \label{ass:ambient-phase}
We compare the theory with and without the defect at the same temperature and angular potentials, keeping the local bulk sources fixed away from the defect. We assume that inserting the defect leaves the ambient fluid in the same thermal phase. At leading hydrostatic order, a fluid element far from the defect therefore obeys the bulk equation of state $p_{\rm bulk}(T_{\rm loc})=c_{\rm th}T_{\rm loc}^4$ with the defect-independent value of $c_{\rm th}$.
\item \label{ass:hydrostatic-locality}
At fixed $|\Omega_\parallel|<1$ and $|\Omega_\perp|<1$, we write the high-temperature expansion as
\begin{align}\label{eq:defect-high-temperature-expansion}
    \log\mathcal{Z}_{\D}(\beta,\Omega_\parallel,\Omega_\perp)
\sim \sum_p \beta^p \mathcal{F}_{\D,p}(\Omega_\parallel,\Omega_\perp)
    \quad (\beta\to0) \, .
\end{align}
For the powers $p$ considered here, we assume that each coefficient can be computed from a local hydrostatic EFT,
\begin{align}\label{eq:aDp}
\mathcal{F}_{\D,p}
    = \int_{S^3}\d V_{S^3}\,a_{{\rm bulk},p}
      + \int_{S^1_{\D}}\d\ell\,a_{\D,p} \, .
\end{align}
Here $S^1_{\D}$ is the spatial defect circle. Each integrand depends on the background fields and their derivatives.\footnote{For the bulk derivative expansion, see~\cite{Banerjee:2012iz,Jensen:2012jh,Benjamin:2023qsc}. The equilibrium partition function of a fluid with an interface can also contain local surface terms~\cite{Armas:2015ssd}.} The same local expansion gives the coefficient in $\log\mathcal{Z}_0$ as
\begin{align}
    \mathcal{F}_{0,p}=\int_{S^3}\d V_{S^3}\,a_{{\rm bulk},p} \, .
\end{align}
In this local description, the same bulk density $a_{{\rm bulk},p}$ enters $\mathcal{F}_{\D,p}$ and $\mathcal{F}_{0,p}$ by assumption~\ref{ass:ambient-phase}.
\end{enumerate}
Under these assumptions, we now determine the local temperature on the unit sphere to see where the pressure integral develops its transverse pole.

\subsection{The geometry of the transverse light-cone limit}
\label{sec:transverse-light-cone-geometry}

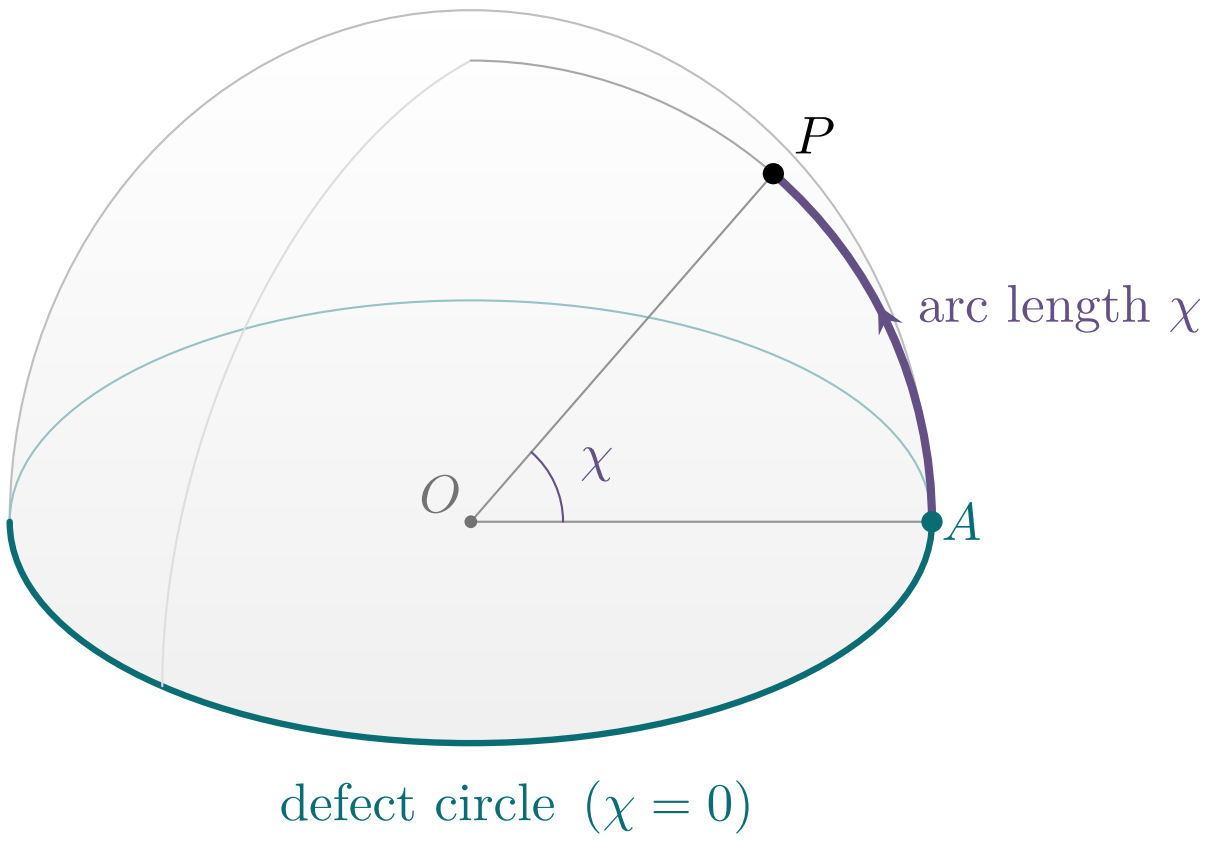
\begin{figure}
\centering
\begin{tikzpicture}[x=3.05cm,y=3.05cm,line cap=round,line join=round,
every node/.style={font=\small,inner sep=1.6pt}]
\definecolor{defectInk}{HTML}{096D73}
\definecolor{arcInk}{HTML}{645085}
\def\pointangle{49}
\def\viewdepth{.48}
\def\startazimuth{-110}
\pgfmathsetmacro{\rimheight}{sqrt(1+\viewdepth^2)}
\coordinate (O) at (0,0);
\coordinate (A) at (1,0);
\coordinate (B) at (0,1);
\coordinate (P) at (\pointangle:1);
\coordinate (Q) at ({cos(\startazimuth)},{\viewdepth*sin(\startazimuth)});

\shade[top color=white,bottom color=black!6]
(A) arc[start angle=0,end angle=180,x radius=1,y radius=\rimheight]
arc[start angle=180,end angle=360,x radius=1,y radius=\viewdepth] -- cycle;
\draw[black!25] (A) arc[start angle=0,end angle=180,x radius=1,y radius=\rimheight];
\draw[defectInk!42,thin] (A) arc[start angle=0,end angle=180,x radius=1,y radius=\viewdepth];
\draw[defectInk,line width=1.2pt] (-1,0)
arc[start angle=180,end angle=360,x radius=1,y radius=\viewdepth];
\draw[black!13] plot[domain=0:90,variable=\u,samples=41]
  ({cos(\u)*cos(-132)},
   {sin(\u)+\viewdepth*cos(\u)*sin(-132)});
\draw[black!42,thin] (A)--(O)--(P);
\draw[arcInk,thin] (.20,0) arc[start angle=0,end angle=\pointangle,radius=.20];
\node[text=arcInk] at ({.5*\pointangle}:.30) {$\chi$};
\draw[black!34] (P) arc[start angle=\pointangle,end angle=90,radius=1];
\draw[arcInk,line width=1.55pt] (A)
arc[start angle=0,end angle=\pointangle,radius=1];
\draw[arcInk,line width=1.2pt,-stealth] (15:1)
arc[start angle=15,end angle=28,radius=1];
\node[text=arcInk,anchor=west] at (26:1.055) {arc length $\chi$};

\fill[black!55] (O) circle[radius=1.2pt] node[above left] {$O$};
\fill[defectInk] (A) circle[radius=2pt] node[right] {$A$};
\fill[black] (P) circle[radius=2pt] node[above right=2pt] {$P$};
  \node[defectInk,below] at (.10,-.54) {defect circle $\, (\chi=0)$};
\end{tikzpicture}
\caption{Geodesic distance from the defect on the unit $S^3$.}
\label{fig:placeholder}
\end{figure}

Consider a spatial slice of the Lorentzian cylinder $\mathbb R_t\times S^3$. Let $x=(x^1,x^2)$ and $y=(y^1,y^2)\coloneqq(x^3,x^4)$ be the projections of a point on the unit $S^3$ onto the defect plane and the transverse plane, respectively. Since $|x|^2+|y|^2=1$, we can write
\begin{align}\label{eq:rotation-sphere-coordinates}
    x^1+\i x^2 = \cos\chi\,e^{\i\phi_\parallel}\, , \quad
    y^1+\i y^2 = \sin\chi\,e^{\i\phi_\perp}\, , \quad
    0\leq\chi \leq \frac{\pi}{2}\, . 
\end{align}
The rotations generated by $J_\parallel=M_{12}$ and $J_\perp=M_{34}$ shift the angles $\phi_\parallel$ and $\phi_\perp$, respectively. Both angles have period $2\pi$, and the corresponding orbit radii are $\cos\chi$ and $\sin\chi$. The induced metric is
\begin{align}\label{eq:rotation-cylinder-metric}
\d s^2_{S^3}
    = \d\chi^2 + \cos^2\chi \, \d\phi_\parallel^2 + \sin^2\chi \, \d\phi_\perp^2 \, .
\end{align}
At $\chi=0$, we have $y=0$ and the $\phi_\parallel$ circle is the spatial defect. At $\chi=\pi/2$, we have $x=0$ and the transverse circle reaches unit (maximal) radius. For $0<\chi<\pi/2$, the two rotations sweep out a torus $S^1_{\cos\chi}\times S^1_{\sin\chi}$.

In the slice at fixed $\phi_\perp$ shown in figure~\ref{fig:placeholder}, the defect is the equator and $\chi$ is latitude. On the unit $S^3$, the meridian arc $AP$ gives the geodesic distance $\chi(P)$ from $P$ to the defect, as follows from \eqref{eq:rotation-cylinder-metric}. The transverse orbit thus reaches its largest radius on the great circle farthest from the defect, namely a distance $\pi/2$ away.

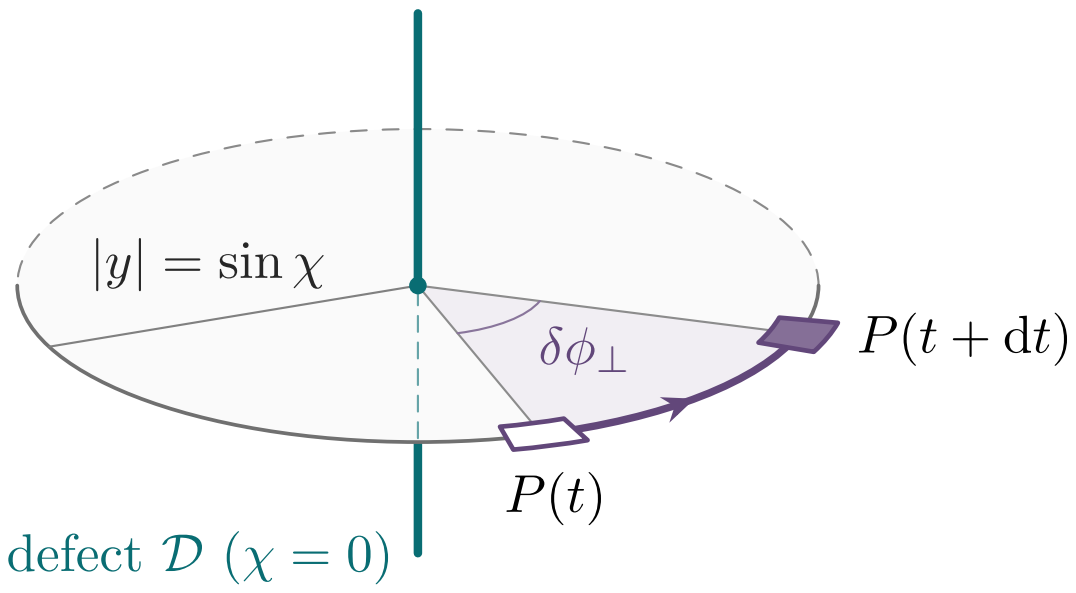
\begin{figure}[tbp]
\centering
\begin{tikzpicture}[
x=1cm,y=1cm,line cap=round,line join=round,
every node/.style={font=\small,inner sep=1.8pt}]
\definecolor{defectInk}{HTML}{096D73}
\definecolor{flowInk}{HTML}{62477A}
\def\angleFrom{-72}
\def\angleTo{-18}
\def\parcelHalfAngle{5.2}
\draw[defectInk,line width=1.6pt] (0,-1.77) -- (0,-1.025);
\begin{scope}[xscale=2.65,yscale=1.035]
\fill[black!2] (0,0) circle[radius=1];
\draw[black!46,thin,dashed] (0:1) arc[start angle=0,end angle=180,radius=1];
\draw[black!56,line width=.7pt] (180:1) arc[start angle=180,end angle=360,radius=1];
\draw[defectInk!63,thin,densely dashed] (0,-.975) -- (0,0);

\draw[black!50,thin] (0,0) -- (203:1);
\coordinate (radiusText) at (203:.57);
\fill[flowInk!9] (0,0) -- (\angleFrom:1)
    arc[start angle=\angleFrom,end angle=\angleTo,radius=1] -- cycle;
\draw[black!45,thin] (\angleFrom:1) -- (0,0) -- (\angleTo:1);
\draw[flowInk!75,thin] (\angleFrom:.32)
    arc[start angle=\angleFrom,end angle=\angleTo,radius=.32];
\coordinate (angleText) at ({(\angleFrom+\angleTo)/2}:.59);

\draw[flowInk,line width=1.4pt,decoration={markings,
    mark=at position .56 with {\arrow{Stealth[length=6pt,width=5pt]}}},
    postaction={decorate}]
    (\angleFrom:1) arc[start angle=\angleFrom,end angle=\angleTo,radius=1];

\foreach \angleCentre/\cellFill in {\angleFrom/white,\angleTo/{flowInk!78}} {
  \draw[draw=flowInk,fill=\cellFill,line width=.88pt]
      ({\angleCentre-\parcelHalfAngle}:.925)
      arc[start angle={\angleCentre-\parcelHalfAngle},
          end angle={\angleCentre+\parcelHalfAngle},radius=.925]
      -- ({\angleCentre+\parcelHalfAngle}:1.075)
      arc[start angle={\angleCentre+\parcelHalfAngle},
          end angle={\angleCentre-\parcelHalfAngle},radius=1.075]
      -- cycle;
}
\coordinate (early) at (\angleFrom:1.11);
\coordinate (late) at (\angleTo:1.11);

\end{scope}

\draw[defectInk,line width=1.6pt] (0,0) -- (0,1.80);
\fill[defectInk] (0,0) circle[radius=1.65pt];
\node[anchor=east,text=defectInk] at (-.09, -1.8)
{defect $\mathcal D$ ($\chi=0$)};
\node[above=3.5pt,text=black!85] at (radiusText) {$|y|=\sin\chi$};
\node[text=flowInk] at (angleText) {$\delta\phi_\perp$};
\node[below=2pt] at (early) {$P(t)$};
\node[right=1pt] at (late) {$P(t+\mathrm{d}t)$};
\end{tikzpicture}
\caption{Transverse motion of a fluid element around the defect circle, shown locally as a straight line. The view rotates with the fluid in the parallel direction. During a time interval $\d t$, the element moves from the outlined patch to the shaded patch, sweeping out an angle $\delta\phi_\perp=\Omega_\perp\,\d t$ on a circle of radius $\sin\chi$. The figure omits the motion in the parallel direction. }
\label{fig:fluid-element-rotation}
\end{figure}

The combination $D-\Omega_\parallel J_\parallel-\Omega_\perp J_\perp$ in the defect partition function \eqref{eq:defect-character-spectrum} is the Hamiltonian in the rotating frame. In particular, in rotating equilibrium, the angular potentials $\Omega_\parallel$ and $\Omega_\perp$ in $\mathcal{Z}_{\D}$ are the angular velocities of the fluid in the two planes~\cite{Bhattacharyya:2007vs}. Consider the fluid element $P(t)$ in figure~\ref{fig:fluid-element-rotation}. During a time interval $\d t$, a fluid element stays at the same distance $\chi$ from the defect. Its angular coordinates change by $\delta\phi_\parallel=\Omega_\parallel\,\d t$ and $\delta\phi_\perp=\Omega_\perp\,\d t$. Figure~\ref{fig:fluid-element-rotation} shows the motion in a frame rotating with the fluid along the defect.

The arc swept out in the figure has length $\sin\chi\,|\delta\phi_\perp|$. For an observer at rest on the cylinder, the fluid element also moves a distance $\cos\chi\,|\delta\phi_\parallel|$ in the parallel direction. The two directions are orthogonal, so the metric \eqref{eq:rotation-cylinder-metric} gives the speed
\begin{align}\label{eq:rotation-fluid-speed}
v_{\rm rot}^2(\chi)
\coloneqq \Omega_\parallel^2\cos^2\chi
    + \Omega_\perp^2\sin^2\chi \, .
\end{align}
Now hold $\beta$ and $\Omega_\parallel$ fixed with $|\Omega_\parallel|<1$, and take the transverse light-cone limit $\Omega_\perp\to1^-$. On the defect $\chi=0$, the transverse orbit has zero radius, so the speed there stays at
$|\Omega_\parallel|$ however close $\Omega_\perp$ is to one. To see where the fluid approaches the speed of light, note that
\begin{align}
1-v_{\rm rot}^2(\chi)
    \;\longrightarrow\;
    (1-\Omega_\parallel^2)\cos^2\chi \, .
\end{align}
At every fixed $\chi<\pi/2$ this limit is positive. It vanishes only on the transverse great circle at $\chi=\pi/2$, precisely where the fluid is farthest from the defect.

The temperature measured in the local rest frame of the fluid is~\cite{Bhattacharyya:2007vs, Becattini:2016stj}
\begin{align}\label{eq:rotation-local-temperature}
T_{\rm loc}(\chi)
    \coloneqq \frac{1}{\beta\sqrt{1-v_{\rm rot}^2(\chi)}} \, .
\end{align}
On the defect this temperature stays fixed at $1/(\beta\sqrt{1-\Omega_\parallel^2})$. On the transverse great
circle it grows without bound, even though the temperature $1/\beta$ in the partition function is held fixed.

\subsection{The hydrodynamic origin of the transverse light-cone pole}
\label{sec:hydrodynamic-transverse-pole}

In the previous subsection, we saw that in the transverse light-cone limit the fluid approaches the speed of light on the great circle farthest from the defect, at $\chi=\pi/2$. How does the rapidly rotating fluid near this circle produce a pole in $\log\mathcal{Z}_{\D}$? To answer this question, we use the hydrostatic effective field theory of the four-dimensional ambient conformal fluid.\footnote{We need only the ideal-fluid pressure to obtain the leading high-temperature term in the residue of the transverse pole. For higher-order terms in conformal hydrodynamics, see~\cite{Loganayagam:2008is,Baier:2007ix} and the fluid/gravity arguments in~\cite{Bhattacharyya:2007vjd}.}

At leading order in derivatives, the common bulk contribution to \eqref{eq:defect-high-temperature-expansion} is $W_{\rm bulk}^{(0)}=\beta^{-3}\mathcal{F}_{0,-3}$. It is given by the integral of the local pressure~\cite{Bhattacharyya:2007vs},\footnote{Here, for simplicity, we work in the normal phase of the ambient fluid and set the chemical potentials for all internal charges to zero.}
\begin{align}\label{eq:ambient-hydrostatic-pressure}
W_{\rm bulk}^{(0)}
    = \beta \int_{S^3} \d V_{S^3}\,
      p\bigl(T_{\rm loc}(\chi)\bigr) \, ,
\quad
    p(T) = c_{\rm th} T^4 \, ,
\end{align}
where $\d V_{S^3}$ is the volume element on a constant-$t$ slice, and $c_{\rm th}$ is the thermal pressure coefficient of the ambient CFT. Thus, the temperature profile in \eqref{eq:rotation-local-temperature} gives the distribution of pressure on the sphere.

To determine which part of the sphere supplies the pole, set $u=\cos^2\chi$. In this coordinate, the transverse great circle is located at $u=0$ and the defect at $u=1$. With $\delta_\parallel\coloneqq1-\Omega_\parallel^2$ and $\delta_\perp\coloneqq1-\Omega_\perp^2$, we have $1-v_{\rm rot}^2=\delta_\perp(1-u)+\delta_\parallel u$. After integrating over both angles we use $\d u=-2\sin\chi\cos\chi\,\d\chi$ to write the pressure integral as
\begin{align}\label{eq:ambient-rotating-fluid}
\begin{aligned}
W_{\rm bulk}^{(0)}
&= \frac{2\pi^2 c_{\rm th}}{\beta^3}
\int_0^1
\frac{\d u}{[\delta_\perp(1-u)+\delta_\parallel u]^2}
\\
&= \frac{2\pi^2 c_{\rm th}}
            {\beta^3(1-\Omega_\parallel^2)(1-\Omega_\perp^2)} \, .
\end{aligned}
\end{align}
Using $1-\Omega_\perp^2=\eta(2-\eta)$, we find the pressure contribution at fixed $\beta$ and $|\Omega_\parallel|<1$ has a simple pole
\begin{align}\label{eq:ambient-transverse-pole}
W_{\rm bulk}^{(0)}
= \frac{\pi^2 c_{\rm th}}{\beta^3(1-\Omega_\parallel^2)}
      \frac{1}{\eta} + O(1) \, .
\end{align}
At fixed $\beta$ and $\Omega_\parallel$, the part of the integral that diverges as $\eta\to0^+$ comes from $u$ of order $\delta_\perp/\delta_\parallel$ or less. This is a tube of angular width $\sim\sqrt{\delta_\perp/\delta_\parallel}$ about the transverse great circle at $u=0$. The pressure there is of order $\eta^{-2}$ and the volume of the tube is of order $\eta$, giving the $1/\eta$ term in $W_{\rm bulk}^{(0)}$.\footnote{For the regular monodromy defect, the background connection is locally pure gauge near each point of the transverse great circle, so the local bulk pressure is unchanged.}

On the defect circle the transverse orbit has zero radius, so $T_{\rm loc}(0)=1/[\beta\sqrt{1-\Omega_\parallel^2}]$ is independent of $\Omega_\perp$. The surface pressure, $c_{\D,\rm th}T_{\rm loc}^2$ by dimensional analysis, contributes $2\pi\beta c_{\D,\rm th}T_{\rm loc}(0)^2=2\pi c_{\D,\rm th}/[\beta(1-\Omega_\parallel^2)]$ to $\log\mathcal{Z}_{\D}$. This $\beta^{-1}$ term has a finite $\eta\to0^+$ limit. Thus~\eqref{eq:ambient-transverse-pole} gives the full leading high-temperature residue from the bulk equation of state. Terms with derivatives in the bulk hydrostatic action can also carry a transverse pole. For the regular monodromy defect of the free complex scalar, the limit $\eta\to0^+$ has already been taken at fixed $\beta$ in~\eqref{eq:monodromy-transverse-residue}. To see the first derivative correction, we need only expand its residue $R(\beta,\Omega_\parallel)$ about $\beta=0$ at fixed $\Omega_\parallel$. The first two terms are
\begin{align}
R(\beta,\Omega_\parallel)
= \frac{\pi^4}{45\beta^3(1-\Omega_\parallel^2)}
  -\frac{\pi^2(1+\Omega_\parallel^2)}{36\beta(1-\Omega_\parallel^2)}
  +O(1) \, .
\end{align}
The coefficient of $1/[\beta^3(1-\Omega_\parallel^2)]$ is thus $\pi^4/45$, as predicted by~\eqref{eq:ambient-transverse-pole} for a free complex scalar with $c_{\rm th}=\pi^2/45$~\cite[eq.~(4.1)]{Benjamin:2023qsc}. The term of order $1/\beta$ is the first bulk derivative correction to $R$. Both terms are independent of $v$.

Let us estimate the dimensions of the large-transverse-spin states that produce this pole. The state--operator correspondence lets us evaluate $\mathcal{Z}_{\D}$ by summing over defect operators. A term with dimension $\widehat\Delta$ and spins $(j,s)$ carries the Boltzmann factor $e^{-\beta\widehat\tau+\mu j-\lambda s}$. Our variables are
\begin{align}
    \widehat\tau=\widehat\Delta-s \,  ,\quad
    \mu=\beta\Omega_\parallel\, ,\quad
    \lambda=\beta\eta \, .
\end{align}
We now Legendre transform $W=\log\mathcal{Z}_{\D}$ at fixed $(\widehat\tau,j,s)$. At the extremum of $W+\beta\widehat\tau-\mu j+\lambda s$ in $(\beta,\mu,\lambda)$ we have
\begin{align}
    s_\star=-\left.\partial_\lambda W\right|_{\beta,\mu}\, , 
\quad
    \widehat\Delta_\star-s_\star
    =-\left.\partial_\beta W\right|_{\lambda,\mu}\, . 
\end{align}
The symbol $\star$ labels the saddle. At high temperature, retaining $W\sim\pi^2 c_{\rm th}/[\lambda(\beta^2-\mu^2)]$ in these two equations is sufficient to leading order by~\eqref{eq:ambient-transverse-pole}. Differentiation gives
\begin{align}
s_\star
\sim \frac{\pi^2 c_{\rm th}}
                  {(\beta^2-\mu^2)\lambda^2}\, , \quad 
\frac{\widehat\Delta_\star-s_\star}{s_\star}
\sim \frac{2\eta}{1-\Omega_\parallel^2}
    \longrightarrow 0 \, . 
\end{align}
The second equation gives $\widehat\Delta_\star\sim s_\star$.

It is useful to compare with the defect bootstrap~\cite{Lemos:2017vnx}. For two bulk scalars in the light-cone limit~\cite{Lemos:2017vnx}, it is the identity operator in their bulk OPE that gives the leading singularity. Provided the defect-channel inversion formula is applicable, this singularity has to be reproduced by families of defect primaries of nonzero OPE weight. The transverse twists of these families satisfy~\cite{Lemos:2017vnx}
\begin{align}
\widehat\Delta_m(s)-s \longrightarrow \Delta_\phi+2m
\quad (s\to\infty,\ m\ \text{fixed}) \, .
\end{align}
Here $\Delta_\phi$ is the dimension of the external scalar and $m$ labels the family. The thermal trace sums over the full spectrum. At fixed small $\beta$ and fixed $\Omega_\parallel$, its leading hydrostatic saddle has $\widehat\Delta_\star-s_\star\propto\sqrt{s_\star}$. Both results give unit slope in transverse spin.\footnote{In ambient CFTs, large-spin double-twist families can approach finite twist~\cite{Fitzpatrick:2012yx,Komargodski:2012ek}, and large-spin operators in gauge theories can have logarithmically growing twist~\cite{Alday:2007mf}.} In the semiclassical picture of~\cite[sec.~4]{Lemos:2017vnx}, a bulk excitation with large transverse spin moves close to the speed of light along the great circle farthest from the defect. In our thermal ensemble, the ambient fluid near that same circle carries the large transverse spin. Integrating its pressure as in~\eqref{eq:ambient-rotating-fluid} fixes the leading high-temperature contribution to the residue of the transverse pole. A natural question for future work is whether the defect light-cone bootstrap can constrain the density of states near the thermal saddle.

\section{The double light-cone limit and its semiclassical regime}
\label{sec:double-light-cone}

As previously discussed, we first expand $\log\mathcal Z_{\D}$ as $\beta\to0$ at fixed subluminal angular velocities. Then we take $\Omega_\perp\to1^-$ in the pressure term. On the defect, $T_{\rm loc}(0)=\beta^{-1}(1-\Omega_\parallel^2)^{-1/2}$. The factor in front of $1/\beta$ remains finite in the transverse limit at fixed $|\Omega_\parallel|<1$. However, this factor diverges as $\Omega_\parallel\to1$ and hence the defect pressure may contribute to the parallel pole in $\log\mathcal Z_{\D}$ at leading hydrostatic order. To study defect states with large angular momenta in both planes, we take the \emph{double light-cone limit},
\begin{align}\label{eq:double-light-cone-limit}
    \varepsilon \coloneqq 1-\Omega_\parallel \to 0^+ \, ,
\quad
    \eta \coloneqq 1-\Omega_\perp \to 0^+ \, ,
\end{align}
holding $\beta>0$ and the positive ratio $\varepsilon/\eta$ fixed.\footnote{For the corresponding limit of the ambient CFT, see~\cite{Anand:2025mfh,Komargodski:2026ain} and eq.~(4) of~\cite{Advant:2026cqt}.}

Equation~\eqref{eq:rotation-fluid-speed} shows that the fluid approaches the speed of light throughout $S^3$, so the angular factor $\beta T_{\rm loc}(\chi)$ now diverges everywhere. In the hydrostatic calculation we apply \eqref{eq:double-light-cone-limit} to the bulk and defect pressure coefficients in the high-temperature expansion. For the regular monodromy defect, \eqref{eq:monodromy-double-light-cone} gives the angular limit of the exact partition function at any fixed $\beta>0$.

\subsection{Bulk and defect contributions to the poles}

At leading order in derivatives, the hydrostatic partition function receives a pressure contribution from the ambient fluid and a pressure contribution from the surface defect. Based on assumption~\ref{ass:ambient-phase}, the ambient pressure term is identical for ensembles with and without the defect. We can expand the pressure integral \eqref{eq:ambient-rotating-fluid} by writing $1-\Omega_\parallel^2=\varepsilon(2-\varepsilon)$ and $1-\Omega_\perp^2=\eta(2-\eta)$. This yields
\begin{align}\label{eq:double-bulk-pressure-poles}
W_{\rm bulk}^{(0)}
= \frac{2\pi^2 c_{\rm th}}
{\beta^3\varepsilon\eta(2-\varepsilon)(2-\eta)}
= \frac{\pi^2 c_{\rm th}}{2\beta^3}
\left[
\frac{1}{\varepsilon\eta}
+\frac{1}{2\varepsilon}
+\frac{1}{2\eta}
+O(1)
       \right] \, .
\end{align}
At fixed positive $\varepsilon/\eta$, the remainder is finite.

For the defect term, we define $p_{\D}(T)$ as the excess thermal free energy per unit length of a planar defect, subtracted by the ambient free energy at the same temperature. The leading local pressure term must depend on temperature in a way fixed by conformal invariance as follows:
\begin{align}
    p_{\D}(T)=c_{\D,\rm th}T^2 \, .
\end{align}
The dimensionless coefficient $c_{\D,\rm th}$ quantifies the thermal response of the defect in its ambient CFT.\footnote{For a temporal conformal line, the thermal stress-tensor one-point function also yields the defect free energy~\cite{Barrat:2024aoa}. In a thermally screened theory, a spatial line is characterized by its own geometric effective action, starting with a temperature-dependent tension~\cite{Barrat:2026pip}.}

On the spatial defect circle $\chi=0$ the transverse orbit is of radius zero. From~\eqref{eq:rotation-local-temperature} it then follows that the temperature along the circle is uniform, $T_{\rm loc}(0)=1/[\beta\sqrt{1-\Omega_\parallel^2}]$. The defect contribution therefore is
\begin{align}\label{eq:double-defect-pressure-pole}
W_{\rm def}^{(0)}
    = \beta\int_{S^1_{\D}}\d\ell\,
p_{\D}\bigl(T_{\rm loc}(0)\bigr)
= \frac{2\pi c_{\D,\rm th}}{\beta(1-\Omega_\parallel^2)}
     = \frac{\pi c_{\D,\rm th}}{\beta\varepsilon}+O(1) \, .
\end{align}
At order $\beta^{-3}$, all three residues in \eqref{eq:double-bulk-pressure-poles} are thus determined by the ambient pressure. At order $\beta^{-1}$, the defect pressure gives a contribution \eqref{eq:double-defect-pressure-pole} to the parallel residue, and higher-derivative bulk terms can contribute to all three residues as well. Dividing out the defect-free partition function in $\mathcal{Z}_{\D}/\mathcal{Z}_0$ removes the common bulk terms, and the leading parallel pole that survives measures the defect thermal coefficient.

\subsection{The large-spin saddle and spin fluctuations}

We extract the semiclassical large-spin saddle from the mixed pole $W_{\rm mix}=\pi^2c_{\rm th}/(2\beta\lambda_\parallel\lambda_\perp)$, with $\lambda_\parallel=\beta\varepsilon$ and $\lambda_\perp=\beta\eta$. As in the previous section, use $\beta$, $\lambda_\parallel$, and $\lambda_\perp$ as independent sources in the Legendre transform. For the leading high-temperature pressure term it suffices to differentiate its mixed pole. In this way we find
\begin{align}
\langle J_\parallel\rangle \sim
        \frac{W_{\rm mix}}{\lambda_\parallel} \, ,
\quad
\langle J_\perp\rangle \sim
        \frac{W_{\rm mix}}{\lambda_\perp} \, , \quad 
\langle D-J_\parallel-J_\perp\rangle \sim
        \frac{W_{\rm mix}}{\beta} \, .
\end{align}
Fix the ratio $\varepsilon/\eta$ in taking the limit. Each spin is then of order $\eta^{-3}$, but the excess dimension is only of order $\eta^{-2}$. Their relative variances go as $1/W_{\rm mix}$, so within the states selected by the trace one has $\widehat\Delta\simeq J_\parallel+J_\perp$.

Without defects, the two planes of rotation are equivalent. When the angular velocities are identical, i.e. $\Omega_\parallel=\Omega_\perp$, the thermal ensemble is invariant under exchange of the two planes. The mean spins are thus identical, $\langle J_\parallel\rangle_0=\langle J_\perp\rangle_0$. A surface defect along the parallel rotation circle breaks this exchange symmetry. The mean spin difference $\langle J_\perp-J_\parallel\rangle_{\D}$ can be used as a quantifier of the spin asymmetry.

We examine how this asymmetry behaves in the double light-cone limit. To this end, we first write the spin asymmetry as a derivative,
\begin{align}
\langle J_\perp-J_\parallel\rangle_{\D}
=
\left.
\frac{1}{\beta}
\bigl(\partial_\varepsilon-\partial_\eta\bigr)
    \log\frac{\mathcal{Z}_{\D}}{\mathcal{Z}_0}
    \right|_{\varepsilon=\eta} \, .
\end{align}
At leading hydrostatic order, the parallel pole in \eqref{eq:double-defect-pressure-pole} gives
\begin{align}
\beta\eta^2\langle J_\perp-J_\parallel\rangle_{\D}
\longrightarrow -\frac{\pi c_{\D,\rm th}}{\beta}
    \quad (\eta\to0^+) \, .
\end{align}
For the regular monodromy defect, the exact expansion \eqref{eq:monodromy-double-light-cone} gives $A(\beta,0)-A(\beta,v)$ for the same limit at any fixed $\beta>0$.

For comparison with the mean, the thermal variance of $J_\perp-J_\parallel$ is the following second derivative of $\log\mathcal{Z}_{\D}$,
\begin{align}
\begin{aligned}
    \operatorname{Var}_{\D}(J_\perp-J_\parallel) 
&\coloneqq
    \langle (J_\perp-J_\parallel)^2\rangle_{\D} - \langle J_\perp-J_\parallel\rangle_{\D}^2 \\
&=
\left.
\frac{1}{\beta^2}
\bigl(\partial_\varepsilon-\partial_\eta\bigr)^2
    \log\mathcal{Z}_{\D}
    \right|_{\varepsilon=\eta} \, .
\end{aligned}
\end{align}
On inserting the two hydrostatic pressure terms \eqref{eq:double-bulk-pressure-poles} and \eqref{eq:double-defect-pressure-pole}, the leading result becomes
\begin{align}
    \operatorname{Var}_{\D}(J_\perp-J_\parallel)
=
\frac{\pi^2 c_{\rm th}}{\beta^5\eta^4}
+O(\eta^{-3})
    \quad (\eta\to0^+) \, .
\end{align}
In units of the leading hydrostatic width, the mean value is
\begin{align}
\frac{\langle J_\perp-J_\parallel\rangle_{\D}}
         {\sqrt{\operatorname{Var}_{\D}(J_\perp-J_\parallel)}}
\longrightarrow
-c_{\D,\rm th}\sqrt{\frac{\beta}{c_{\rm th}}}
    \quad (\eta\to0^+) \, .
\end{align}
All powers of $\eta$ cancel in this ratio. A nonzero defect thermal coefficient shifts the mean by a fixed fraction of the width, a fraction of order $\sqrt\beta$ at the high temperatures considered here. For $c_{\D,\rm th}<0$ the mean transverse spin is the larger one at equal angular velocities.

For the regular monodromy defect, the exact double light-cone expansion \eqref{eq:monodromy-double-light-cone} gives the same ratio at high temperature,\footnote{Note that, for the regular monodromy defect, taking the high-temperature and double light-cone limits in either order gives the same coefficient of $\sqrt{\beta}$ in this ratio.}
\begin{align}
\frac{\langle J_\perp-J_\parallel\rangle_{\D_v}}
         {\sqrt{\operatorname{Var}_{\D_v}(J_\perp-J_\parallel)}}
\longrightarrow
\frac{A(\beta,0)-A(\beta,v)}{\sqrt{2F_0(\beta)}}\simeq
\frac{\sqrt{5}}{2}v(1-v)\sqrt{\beta}
    \quad (\beta\to0^+, \eta\to0^+) \, .
\end{align}
The coefficient on the right-hand side agrees with the hydrostatic prediction using the free-scalar pressure coefficient $c_{\rm th}=\pi^2/45$~\cite[eq.~(4.1)]{Benjamin:2023qsc} and the defect coefficient $c_{\D_v,\rm th}=-\pi v(1-v)/6$ inferred from the nonrotating planar defect energy~\cite[eq.~(6.59)]{Artico:2026rye}.\footnote{Of course, there are surface defects with $c_{\D,\rm th}>0$. For example, for a free complex scalar monodromy defect, choosing the alternate quantization of the $s=\pm v$ pair with $0<v<1/2$~\cite[eqs.~(3.7a)--(3.7b)]{Bianchi:2021snj} gives $c_{{\rm alt},\rm th}=c_{{\rm reg},\rm th}+\pi v/3 =\pi v(1+v)/6>0$ from the partition function. The thermal entropy of a holographic surface defect described by a probe brane in $\mathrm{AdS}_5$--Schwarzschild gives $c_{\D,\rm th}=\pi^2 L_{\rm AdS}^3 T_{\rm br}/2>0$, where $L_{\rm AdS}$ is the AdS radius and $T_{\rm br}$ is the brane tension~\cite[eq.~(36)]{Jensen:2018rxu}. \label{foot:positive-cDth}}

\subsection{Defect corrections to the density of states}

In the previous subsection, we held the angular velocities fixed and computed the defect-induced shift in the mean spin difference. We now choose target quantum numbers $(\widehat\Delta,j,s)$. We count states whose scaling dimension lies in $[\widehat\Delta-\delta\widehat\Delta,\widehat\Delta+\delta\widehat\Delta]$, whose parallel spin lies in $[j-\delta j,j+\delta j]$, and whose transverse spin lies in $[s-\delta s,s+\delta s]$. How does the defect change the number of states whose quantum numbers lie in these intervals?\footnote{We use the saddle of the rotating partition function to estimate how many states lie in the specified ranges of dimension and spin. In two dimensions, modular invariance gives rigorous bounds on the number of states in an energy interval~\cite{Mukhametzhanov:2019pzy}. At fixed large spin $J$, it also constrains the number of Virasoro primaries whose twist $\Delta-|J|$ lies in a given interval~\cite{Pal:2025yvz}. We leave for future work the question of how the widths of the three intervals affect the accuracy of our four-dimensional saddle-point approximation.}

For the double light-cone limit \eqref{eq:double-light-cone-limit}, we use the excess scaling dimension $Q\coloneqq\widehat\Delta-j-s$. Then, with $\lambda_\parallel=\beta\varepsilon$ and $\lambda_\perp=\beta\eta$, the Boltzmann weight in \eqref{eq:defect-character-spectrum} becomes $e^{-\beta Q-\lambda_\parallel j-\lambda_\perp s}$. Let $\rho_{\D}(Q,j,s)$ denote the spectral density, with a delta function weighted by the degeneracy at each point of the spectrum. The spectral sum \eqref{eq:defect-character-spectrum} then takes the form
\begin{align}\label{eq:double-density-laplace}
    \mathcal{Z}_{\D}
=
    \int_{\mathbb R^3}\d Q'\,\d j'\,\d s'\,
    \rho_{\D}(Q',j',s')\,
e^{-\beta Q'-\lambda_\parallel j'-\lambda_\perp s'}
    \, .
\end{align}
Since the intervals above are specified in $(\widehat\Delta,j,s)$, the number of states in them is
\begin{align}\label{eq:double-density-window}
\int_{\widehat\Delta-\delta\widehat\Delta}
         ^{\widehat\Delta+\delta\widehat\Delta}\d\widehat\Delta'\,
    \int_{j-\delta j}^{j+\delta j}\d j'\,
    \int_{s-\delta s}^{s+\delta s}\d s'\,
\rho_{\D}(\widehat\Delta'-j'-s',j',s')
    \, .
\end{align}
Inverting \eqref{eq:double-density-laplace} gives
\begin{align}\label{eq:double-density-inversion}
\rho_{\D}(Q,j,s)
=
\int_{\mathcal C}
    \frac{\d\beta\,\d\lambda_\parallel\,\d\lambda_\perp}{(2\pi\i)^3}\,
    \mathcal{Z}_{\D}\,e^{\beta Q+\lambda_\parallel j+\lambda_\perp s}
    \, ,
\end{align}
where $\mathcal C$ is a product of vertical contours in the domain of convergence of the trace. At the target values $Q=\widehat\Delta-j-s$ and $(j,s)$, the exponent of the integrand in \eqref{eq:double-density-inversion} is therefore
\begin{align}\label{eq:double-density-exponent}
    \log\mathcal{Z}_{\D}+\beta Q+\lambda_\parallel j+\lambda_\perp s
    \, .
\end{align}
The leading exponential growth of the density follows from the stationary value of \eqref{eq:double-density-exponent} with respect to the three independent sources $(\beta,\lambda_\parallel,\lambda_\perp)$. At leading hydrostatic order, the terms in $\log\mathcal{Z}_{\D}$ are given by the bulk and defect pole expansions \eqref{eq:double-bulk-pressure-poles} and \eqref{eq:double-defect-pressure-pole}.

Keeping the mixed bulk pole of \eqref{eq:double-bulk-pressure-poles} in \eqref{eq:double-density-exponent}, we obtain the saddle equations
\begin{align}\label{eq:double-density-bulk-saddle}
\beta_\star Q
= \lambda_{\parallel,\star}j
= \lambda_{\perp,\star}s
= W_{{\rm mix},\star}
    = \left(\frac{\pi^2 c_{\rm th}}{2}\,Qjs\right)^{1/4} \, ,
\end{align}
where $W_{{\rm mix},\star}$ is the mixed pole evaluated at the saddle. Each of the four terms in \eqref{eq:double-density-exponent} then contributes $W_{{\rm mix},\star}$, giving a leading exponent of $4W_{{\rm mix},\star}$. Equation~\eqref{eq:double-density-bulk-saddle} also fixes the inverse temperature and the two angular potentials,
\begin{align}\label{eq:double-density-saddle-regime}
\beta_\star
    = \left(\frac{\pi^2 c_{\rm th}\,js}{2Q^3}\right)^{1/4}\, , 
\quad
    \varepsilon_\star=\frac{Q}{j}\, , 
\quad
    \eta_\star=\frac{Q}{s} \, .
\end{align}
Let $j/s$ have a fixed positive value. The high-temperature condition $\beta_\star\ll1$ and the double light-cone condition $\varepsilon_\star,\eta_\star\ll1$ give window of $Q$:
\begin{align}
    \left(\frac{\pi^2 c_{\rm th}\,js}{2}\right)^{1/3}\ll Q\ll\min(j,s)\, . 
\end{align}

Keeping $(Q,j,s)$ fixed, we write $\Delta S_{\rm saddle}$ for the change in the saddle value of \eqref{eq:double-density-exponent} when the defect is present, that is, we subtract the saddle value in its absence.
The saddle generally moves under this perturbation. 
The common bulk pressure cancels in the ratio, and the defect pole \eqref{eq:double-defect-pressure-pole} gives
\begin{align}\label{eq:double-density-defect-shift}
\Delta S_{\rm saddle}
    \simeq \left.\log\frac{\mathcal{Z}_{\D}}{\mathcal{Z}_0}\right|_\star
\simeq \frac{\pi c_{\D,\rm th}}{\lambda_{\parallel,\star}}
    = \frac{\pi c_{\D,\rm th}\,j}{W_{{\rm mix},\star}}
    \, .
\end{align}
At fixed $Q$ and $js$, increasing the parallel spin $j$ brings the parallel rotation closer to its bound by \eqref{eq:double-density-saddle-regime}. This raises the local temperature on the defect and increases the magnitude of its entropy correction. For $c_{\D,\rm th}<0$, as for the regular monodromy defect in the free complex scalar theory, the saddle thus predicts a lower coarse-grained entropy in the presence of the defect.
Examples with $c_{\D,\rm th}>0$ are given in footnote~\ref{foot:positive-cDth}.
Determining the window widths for which \eqref{eq:double-density-defect-shift} approximates the logarithm of the ratio of the state counts in \eqref{eq:double-density-window} remains an open question.

\section{A spectral formula for the surface Euler anomaly}
\label{sec:surface-euler-anomaly}

In sections~\ref{sec:semiclassical_dynamics_defect-character} and~\ref{sec:double-light-cone} we took one or both angular velocities towards their bounds to select the large-spin states in the defect partition function. The main goal of this section is to derive the spectral formula for the surface Euler anomaly~\eqref{eq:intro-b-extraction}. For the surface Euler anomaly $b$, the quantity of interest is a coefficient in the high-temperature expansion. We keep the angular velocity fixed and subluminal. The term linear in $\beta$ in $\log(\mathcal{Z}_{\D}/\mathcal{Z}_0)$ then receives a contribution from the cylinder vacuum energy as well as a thermal one. By varying the rotation along the defect circle, we isolate the vacuum contribution and extract $b$ from the defect partition function using \eqref{eq:intro-b-extraction}. In section~\ref{subsec:anomaly-checks}, we test this formula using the exact partition function of a free scalar with a monodromy defect and a holographic probe-brane calculation.

\subsection{Surface Weyl anomaly and the defect partition function}

Consider how the Euler anomaly $b$ enters the defect partition function~\eqref{eq:intro-defect-character}. We need the difference of two Euclidean effective actions, $\Gamma_{\D}[g]\coloneqq-\log(Z_{\D}[g]/Z_0[g])$, where we have subtracted the effective action of the bulk theory without the defect. For a reflection-symmetric surface defect $\Sigma$ we may choose local counterterms such that, when the metric varies by $\delta_\sigma g_{\mu\nu}=2\sigma g_{\mu\nu}$, the Weyl response of this difference takes the
form~\cite{Jensen:2018rxu}
\begin{align}\label{eq:surface-weyl-anomaly}
\delta_\sigma\Gamma_{\D}[g]
    =-\frac{1}{24\pi}\int_\Sigma\d^2y\,\sqrt{\gamma}\,\sigma
    \left(bR_\Sigma+d_1\mathring{\Pi}^{\,i}_{ab}\mathring{\Pi}_i^{\,ab}
                    -d_2 W_{ab}{}^{ab}\right)\, .
\end{align}
The induced metric $\gamma$ on the surface has scalar curvature $R_\Sigma$. The remaining geometric data in this expression are the traceless second fundamental form $\mathring{\Pi}^{\,i}_{ab}$ and the tangential contraction $W_{ab}{}^{ab}$ of the ambient Weyl tensor. Thus $b$ is the Euler coefficient, while $d_1$ and $d_2$ multiply type-B anomalies~\cite{Deser:1993yx}.\footnote{Surface Weyl anomalies were studied for holographic submanifold observables in~\cite{Graham:1999pm} and for Wilson surfaces of a free two-form in six dimensions in~\cite{Henningson:1999xi}. Another example is the codimension-two replica twist operator~\cite{Hung:2014npa}, whose response to changes of shape is given by the displacement operator~\cite{Bianchi:2015liz}.}

\begin{figure}[t]
\centering
\begin{tikzpicture}[
font=\small,
surface edge/.style={draw=teal!65!black, line width=.65pt},
back edge/.style={surface edge, draw=teal!55!black, densely dashed},
proper distance/.style={
{Latex[length=1.6mm]}-{Latex[length=1.6mm]},
draw=black!65, line width=.5pt}
]
\fill[teal!9]
(-1.05,0) -- (-1.05,2.45)
arc[start angle=180,end angle=360,
x radius=1.05cm,y radius=.24cm]
-- (1.05,0)
arc[start angle=0,end angle=-180,
x radius=1.05cm,y radius=.24cm] -- cycle;
\draw[surface edge] (-1.05,0)--(-1.05,2.45)
(1.05,0)--(1.05,2.45);
\draw[back edge] (1.05,0)
arc[start angle=0,end angle=180,
x radius=1.05cm,y radius=.24cm];
\draw[surface edge] (1.05,0)
arc[start angle=0,end angle=-180,
x radius=1.05cm,y radius=.24cm];
\draw[surface edge] (0,2.45) ellipse (1.05cm and .24cm);

    \node at (0,3.02) {Cylinder};
    \node[left] at (-1.10,2.45) {$\tau_+$};
    \node[left] at (-1.10,0) {$\tau_-$};
    \draw[black!35] (1.05,0)--(1.40,0)
                    (1.05,2.45)--(1.40,2.45);
    \draw[proper distance] (1.37,0)--(1.37,2.45)
        node[midway,right] {$NB$};
    \node at (0,-.67)
        {$\left.g_N\right|_\Sigma=N^2\mathrm d\tau^2
            +\mathrm d\phi_\parallel^2$};

    \draw[-{Latex[length=2mm]},line width=.6pt]
        (2.64,1.23)--(4.87,1.23)
        node[midway,above=3pt] {$g_N\mapsto e^{2\tau}g_N$}
        node[midway,below=3pt] {$r=e^\tau$};

    \begin{scope}[xshift=7.27cm]
        \fill[teal!7]
            (-.57,0) -- (-1.23,2.45)
            arc[start angle=180,end angle=360,
                x radius=1.23cm,y radius=.28cm]
            -- (.57,0)
            arc[start angle=0,end angle=-180,
                x radius=.57cm,y radius=.13cm] -- cycle;
        \draw[surface edge] (-.57,0)--(-1.23,2.45)
                             (.57,0)--(1.23,2.45);
        \draw[back edge] (.57,0)
            arc[start angle=0,end angle=180,
                x radius=.57cm,y radius=.13cm];
        \draw[surface edge] (.57,0)
            arc[start angle=0,end angle=-180,
                x radius=.57cm,y radius=.13cm];
        \draw[surface edge] (0,2.45) ellipse (1.23cm and .28cm);

        \node at (0,3.02) {Weyl-rescaled geometry};
        \node[left] at (-1.28,2.45) {$r_+$};
        \node[left] at (-.62,0) {$r_-$};
        \draw[black!35] (.57,0)--(.91,0)
                        (1.23,2.45)--(1.57,2.45);
        \draw[proper distance] (.88,0)--(1.54,2.45)
            node[midway,right] {$N(r_+-r_-)$};
        \node at (0,-.67)
            {$\left.\widetilde g_N\right|_\Sigma=N^2\mathrm d r^2
                +r^2\mathrm d\phi_\parallel^2$};
    \end{scope}
\end{tikzpicture}
\caption{The lapse deformation and its Weyl transform on the defect surface. The end circles are held at fixed $\tau_\pm$, with $B=\tau_+-\tau_-$ and $r_\pm=e^{\tau_\pm}$. The right panel depicts $N>1$ schematically. At $N=1$ the Weyl-rescaled defect is still a flat annulus.}
\label{fig:surface-vacuum-lapse}

\end{figure}
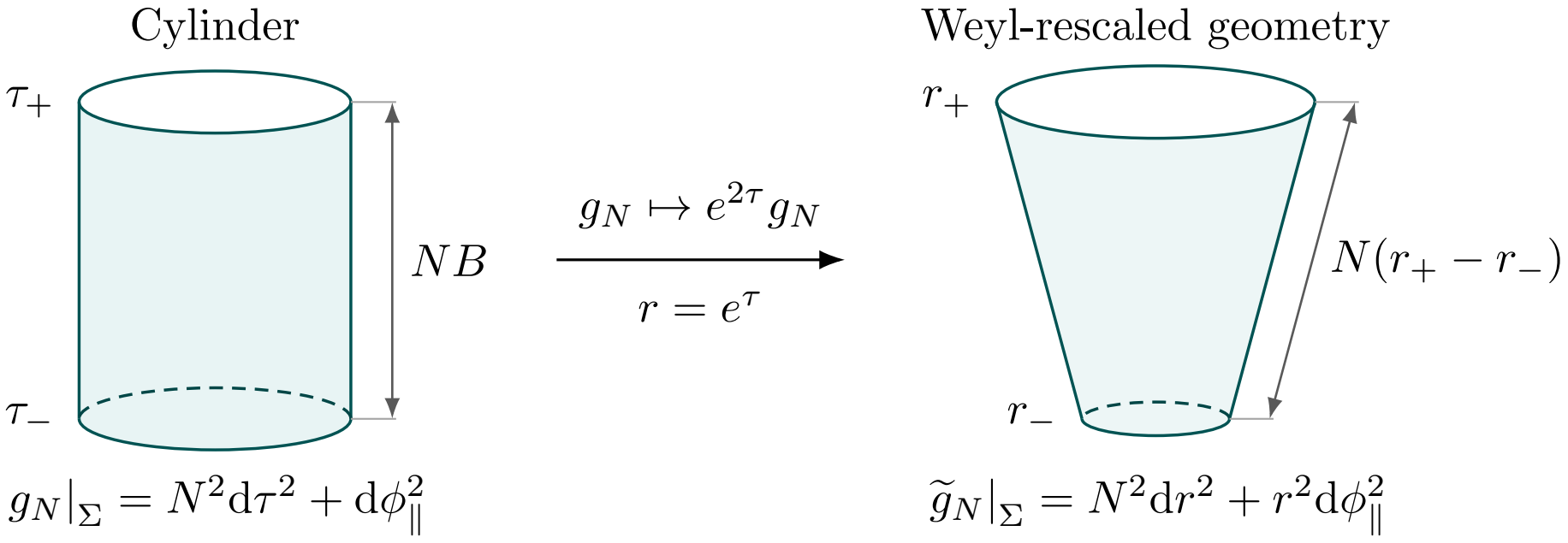

To extract the defect contribution to the vacuum energy,\footnote{The relation between a cylinder vacuum energy and a Weyl anomaly is familiar in two dimensions~\cite{Bloete:1986qm,Affleck:1986bv} and has a higher-dimensional counterpart for bulk CFTs on conformally flat backgrounds~\cite{Herzog:2013ed}.} we vary the metric $g_N$ on the Euclidean cylinder $\mathbb R_\tau\times S^3$ as in \cite[eqs.~(16)--(20)]{Zhou:2026rph}.\footnote{The spatial sphere has unit
radius.} The family we use is
\begin{align}
    g_N = N^2\d\tau^2+\d\Omega_3^2 \, .
\end{align}
Along a curve with all angular coordinates on $S^3$ held fixed, only $\tau$ varies. Its proper length element is $\d s=N\,|\d\tau|$, where $N>0$ is the constant lapse function. The two end circles in the left panel of figure~\ref{fig:surface-vacuum-lapse} are positioning at $\tau_-$ and $\tau_+$. We keep these coordinates fixed as we vary $N$ and write $B\coloneqq\tau_+-\tau_-$. The length of the vertical line joining the circles at fixed angles is
\begin{align}
    \int_{\tau_-}^{\tau_+}N\,\d\tau
=N(\tau_+-\tau_-)
    =NB \, .
\end{align}
With the vacuum prepared at each end, the effective action in the long-cylinder limit takes the form
\begin{align}\label{eq:surface-vacuum-propagation}
\Gamma_{\D}[g_N]
    =NB\,\Delta E_{\rm vac}+O(B^0)
    \qquad (B\to\infty) \, ,
\end{align}
where $\Delta E_{\rm vac}$ is the difference in cylinder vacuum energies with and without the defect. Differentiating \eqref{eq:surface-vacuum-propagation} with respect to $N$ at fixed $B$ therefore gives
\begin{align}\label{eq:energy-casimir}
\Delta E_{\rm vac}
=\lim_{B\to\infty}\frac{1}{B}
      \left.\partial_N\Gamma_{\D}[g_N]\right|_{N=1} \, .
\end{align}
We compute the defect contribution to the cylinder vacuum energy from the change in the effective action under the radial Weyl map \eqref{eq:radial-weyl-map}. With the Weyl factor $e^{2\tau}$ held fixed as we vary $N$, the map takes the form
\begin{align}\label{eq:surface-vacuum-lapse}
g_N \quad\longrightarrow\quad
\widetilde g_N=e^{2\tau}g_N
    =N^2\d r^2+r^2\d\Omega_3^2 \, ,
    \quad r=e^\tau \, .
\end{align}
At $N=1$, this is the map between the defect plane and the cylinder discussed in section~\ref{sec:defect-radial-quantization}. The defect is totally geodesic in $g_N$, and the ambient cylinder is conformally flat. These properties make the type-B densities proportional to $d_1$ and $d_2$, respectively, vanish along the Weyl transformation in \eqref{eq:surface-vacuum-lapse}.

The crucial point is that we can relate the derivative of the effective action with respect to $N$ after the Weyl transformation to the flat-space dilatation charge. At $N=1$, the metric $\widetilde g_1$ is flat. Varying $N$ changes only $\widetilde g_{rr}$, so the lapse derivative is given by an integral of the radial component of the stress tensor $T^{rr}$.
Using $\left.\partial_N\widetilde g_{rr}\right|_{N=1}=2$ in the Euclidean stress-tensor variation of~$\Gamma_{\D}$, we obtain~\cite[appendix~C]{Zhou:2026rph}
\begin{align}
\begin{aligned}
    \left.\partial_N\Gamma_{\D}[\widetilde g_N]\right|_{N=1}
    &=-\int_{r_-}^{r_+}\d r\int_{S_r^3}\d S\,
\langle T^{rr}\rangle_{\rm def}+O(B^0)
\\
    &=-\int_{r_-}^{r_+}\frac{\d r}{r}\,
          \left[r\int_{S_r^3}\d S\,
\langle T^{rr}\rangle_{\rm def}\right]+O(B^0) \, .
\end{aligned}
\end{align}
Here $r_\pm=e^{\tau_\pm}$ and $\langle\cdots\rangle_{\rm def}\coloneqq \langle\cdots\rangle_{\D} - \langle\cdots\rangle_{0}$ denotes the difference of vacuum expectation values with and without the defect. The expression in brackets is the corresponding difference in dilatation charges. The factor of $r$ comes from the vector $r\partial_r$ that generates dilatations, and the stress tensor includes the terms supported on the defect.\footnote{Let $\rho$ denote the transverse distance from the planar defect. The defect can induce a stress-tensor one-point function $\langle T_{ab}\rangle_{\mathrm{def}}=-H\delta_{ab}/\rho^4$, where $(a,b)$ are tangent to the defect. If one excises a small tube around the defect, the exterior contribution to the dilatation charge contains both a divergence and a finite term proportional to $H$. The contact term on the tube wall required by the flat-space Ward--Takahashi identities cancels both contributions~\cite[eqs.~(B8)--(B13)]{Zhou:2026rph}. The spectral formula for $b$ in \eqref{eq:b-extraction} is independent of the renormalization scheme because any shift of the vacuum energy by a finite local counterterm cancels in the vacuum-normalized log ratio $W_{\D}$ in \eqref{eq:defect-character-vacuum-shift}. \label{fn:dilatation-contact-terms}}

The vacuum has zero dilatation charge in both theories, so the lapse derivative of $\Gamma_{\D}[\widetilde g_N]$ has no term proportional to $B$. The cylinder vacuum energy difference \eqref{eq:energy-casimir} can therefore be rewritten as
\begin{align}\label{eq:surface-vacuum-energy-response}
\Delta E_{\rm vac}
=-\lim_{B\to\infty}\frac{1}{B}
\left.\partial_N\left(
\Gamma_{\D}[\widetilde g_N]-\Gamma_{\D}[g_N]
      \right)\right|_{N=1} \, .
\end{align}

Next, we obtain the difference of effective actions in \eqref{eq:surface-vacuum-energy-response} by integrating the surface Weyl anomaly \eqref{eq:surface-weyl-anomaly}. Since the type-B densities vanish along this Weyl transformation, only the Euler term contributes at order $B$. Integrating the Euler anomaly with the geodesic curvature term on the two end
circles~\cite{Herzog:2015ioa} gives the Euler Wess--Zumino functional~\cite[eq.~(16)]{Zhou:2026rph},
\begin{align}
\Gamma_{\D}[\widetilde g_N]-\Gamma_{\D}[g_N]
=-\frac{b}{24\pi}\left[
        \int_\Sigma \d^2y\,\sqrt{\gamma_N}\,
\bigl(\tau R_\Sigma+(\nabla_\Sigma\tau)^2\bigr)
        +2\int_{\partial\Sigma}\d\ell\,k\, \tau
    \right]+O(B^0) \, ,
\end{align}
where $\Sigma$ is the cylinder segment shown in the left panel of figure~\ref{fig:surface-vacuum-lapse}.
Also, $\gamma_N\coloneqq N^2\d\tau^2+\d\phi_\parallel^2$ is the metric induced on $\Sigma$, and $k$ is the geodesic curvature of its end circles. Since $R_\Sigma$ and $k$ are evaluated on $\Sigma$ before the Weyl transformation, they vanish, $R_\Sigma=k=0$. However, the Weyl factor varies along the cylinder, giving
$\sqrt{\gamma_N}(\nabla_\Sigma\tau)^2=N\cdot N^{-2}=1/N$. Integration over $\tau$ and $\phi_\parallel$ supplies factors of $B$ and $2\pi$, respectively. We thus obtain
\begin{align}\label{eq:surface-vacuum-wz}
\Gamma_{\D}[\widetilde g_N]-\Gamma_{\D}[g_N]
    =-\frac{bB}{12N}+O(B^0) \, .
\end{align}
We can now apply \eqref{eq:surface-vacuum-energy-response}. The term extensive in the cylinder length is inversely proportional to the lapse, so its derivative gives
\begin{align}\label{eq:defect-cylinder-vacuum-energy}
\Delta E_{\rm vac}
=-\left.\partial_N\left(-\frac{b}{12N}\right)\right|_{N=1}
    =-\frac{b}{12} \, .
\end{align}

With our choice of signs, \eqref{eq:defect-cylinder-vacuum-energy} agrees with the original derivation in~\cite{Zhou:2026rph}.

The energy of the cylinder vacuum is the reference energy for the trace \eqref{eq:intro-defect-character} in each theory. Restoring the vacuum Boltzmann factor $e^{-\beta E_{\rm vac}}$ gives the path-integral partition function on $S^1_\beta\times S^3$. Let $Z_{\D}(\beta,\omega)$ and $Z_0(\beta,\omega)$ denote these path-integral partition functions at $\Omega_\parallel=\omega$ and $\Omega_\perp=0$. Only their ratio enters below, with the defect counterterms chosen in \eqref{eq:surface-weyl-anomaly}. Using \eqref{eq:defect-cylinder-vacuum-energy}, we obtain
\begin{align}\label{eq:defect-character-vacuum-shift}
\begin{aligned}
W_{\D}(\beta,\omega)
    &= \log\frac{\mathcal{Z}_{\D}(\beta,\omega,0)}
                    {\mathcal{Z}_0(\beta,\omega,0)} \\
    &= \log\frac{Z_{\D}(\beta,\omega)}{Z_0(\beta,\omega)}
       +\beta\Delta E_{\rm vac} \\
&= \log\frac{Z_{\D}(\beta,\omega)}{Z_0(\beta,\omega)}
       -\frac{\beta b}{12} \, .
\end{aligned}
\end{align}
This relates $W_{\D}(\beta,\omega)$ to the surface Euler anomaly~$b$. Finite local counterterms cancel in $W_{\D}$, as explained in footnote~\ref{fn:dilatation-contact-terms}.

\subsection{Extracting $b$ from the rotating partition function}

From \eqref{eq:defect-character-vacuum-shift}, we obtain the surface Euler anomaly $b$ from the coefficient of $\beta$ in the high-temperature expansion of $W_{\D}(\beta,\omega)$. At this order, there is also a contribution from $\log(Z_{\D}/Z_0)$. We use the hydrostatic effective theory to determine
how this thermal contribution varies with $\omega$ and isolate the vacuum term $-\beta b/12$.

We take the limit $\beta\to0$ at fixed $|\omega|<1$. Since the bulk theory and local sources are identical in both ensembles, the local bulk terms cancel in $\log(Z_{\D}/Z_0)$. The defect pressure in \eqref{eq:double-defect-pressure-pole} gives the leading local term,
\begin{align}\label{eq:rotating-defect-high-temperature}
W_{\D}(\beta,\omega)
\sim \frac{2\pi c_{\D,\rm th}}{\beta(1-\omega^2)}
         +\cdots+\beta f_{\D,1}(\omega)+\cdots \, .
\end{align}
Consider the term of order $\beta$ in the logarithm of the path-integral ratio, $\log[Z_{\D}(\beta,\omega)/Z_0(\beta,\omega)]$. Our assumption is that the local thermal action suffices for this term.\footnote{A simple situation in which it suffices is a trivially gapped thermal reduction with correlation lengths of order $\beta$ for static observables in the bulk and on the defect~\cite{Benjamin:2023qsc}. Thermal reduction works differently for a free scalar, where the Matsubara zero mode is gapless at the thermal scale. We will thus check \eqref{eq:b-extraction} from the exact free-scalar partition function with monodromy in section~\ref{subsec:monodromy-anomaly-check}.} Let the angular coordinates rotate with the ensemble. The surface winds around the thermal circle $\tau\sim\tau+\beta$ and the spatial circle $S^1_{\D}$. To find its line element it suffices to set $\chi=0$ in \eqref{eq:rotation-cylinder-metric},
\begin{align}
\d s_\Sigma^2
    = \d\tau^2+(\d\phi_\parallel-\i\omega\,\d\tau)^2 \, .
\end{align}
In the coordinates $(\tau,\phi_\parallel)$ this metric has unit determinant. Its area element $\d\tau\,\d\phi_\parallel$ is therefore independent of the angular velocity. Let $\mathcal L_n$ collect the local scalars with $n$ spatial derivatives of the stationary background on $S^1_{\D}$, weighted by their dimensionless Wilson coefficients. In the thermal expansion~\cite{Benjamin:2023qsc} the length dimension of $\mathcal L_n$ is $-n$. To give a defect free-energy density of length dimension $-2$, a term with $n$ derivatives must take the form $T_{\rm loc}(0)^{2-n}\mathcal L_n$. From
\eqref{eq:rotation-local-temperature}, we obtain
\begin{align}\label{eq:thermal-defect-power-counting}
\begin{aligned}
    \left.\log\frac{Z_{\D}}{Z_0}\right|_{n\,\mathrm{derivatives}}
    &= \int_0^\beta \d\tau\int_0^{2\pi}\d\phi_\parallel\,
         T_{\rm loc}(0)^{2-n}\mathcal L_n \\
&= \beta^{n-1}(1-\omega^2)^{(n-2)/2}
       \int_0^{2\pi}\d\phi_\parallel\,\mathcal L_n \, .
\end{aligned}
\end{align}
At $n=0$ the choice $\mathcal L_0=c_{\D,\rm th}$ recovers the pressure in \eqref{eq:double-defect-pressure-pole}. At $n=2$ the integral instead gives the coefficient multiplying $\beta$ in the thermal term. Combining it with \eqref{eq:defect-character-vacuum-shift} yields
\begin{align}
f_{\D,1}(\omega)
= -\frac{b}{12}
      +\int_0^{2\pi}\d\phi_\parallel\,\mathcal L_2 \, .
\end{align}
Interestingly, the angular dependence of this integral turns out to be fixed up to a single constant. For a defect invariant under reflection along its spatial circle, we find
\begin{align}\label{eq:thermal-defect-angular-dependence}
    \int_0^{2\pi}\d\phi_\parallel\,\mathcal L_2
    = C_{\D}\frac{1+\omega^2}{1-\omega^2} \, ,
\end{align}
where $C_{\D}$ depends on the defect but, importantly, not on $\omega$.

To derive \eqref{eq:thermal-defect-angular-dependence}, we use a Weyl frame in which the thermal circle has the same proper circumference at every spatial point. In the coordinates of \eqref{eq:rotation-cylinder-metric}, the co-rotating Euclidean metric is
\begin{align}\label{eq:rotating-thermal-metric}
\d s_{\rm E}^2
= \d\tau^2+\d\chi^2
      +\cos^2\chi\,(\d\phi_\parallel-\i\omega\,\d\tau)^2
      +\sin^2\chi\,\d\phi_\perp^2 \, .
\end{align}
Along a thermal circle, we vary $\tau$ with the other coordinates $\chi,\phi_\parallel,\phi_\perp$ held fixed. The line element on this curve is
\begin{align}
    \left.\d s_{\rm E}^2\right|_{\rm thermal\ circle}
    = f(\chi)\,\d\tau^2 \, , 
    \quad f(\chi)\coloneqq 1-\omega^2\cos^2\chi \, .
\end{align}
The proper length of the thermal circle is therefore
\begin{align}
    \int_0^\beta \sqrt{f(\chi)}\,\d\tau
= \beta\sqrt{f(\chi)}
    = \frac{1}{T_{\rm loc}(\chi)} \, ,
\end{align}
in agreement with \eqref{eq:rotation-local-temperature}. We divide the metric by $f(\chi)$ to set the coefficient of $\d\tau^2$ to one:
\begin{align}
    \d s_{\rm th}^2 &= f(\chi)^{-1}\d s_{\rm E}^2 \, .
\end{align}
In the rescaled metric, the proper length of the thermal circle is $\beta$ at every spatial point.

At fixed $\beta$ and $\omega$, we connect these two metrics $g_{\rm E}$ and $g_{\rm th}$ by
\begin{align}
    g_u=e^{2u\sigma}g_{\rm E}\, ,\quad
    \sigma \coloneqq -\frac12\log f(\chi) \, ,\quad
    0\leq u\leq 1 \, , 
\end{align}
where $u$ is the interpolation parameter. On the defect at $\chi=0$, the induced metric is
\begin{align}
\d s_{\Sigma,u}^2
= f(0)^{-u}
      \left[\d\tau^2+(\d\phi_\parallel-\i\omega\,\d\tau)^2\right]\, . 
\end{align}
Its coefficients are constant in $(\tau,\phi_\parallel)$, so $R_\Sigma[g_u]=0$ for every $u$. We also note that type-B anomalies proportional to $d_1$ and $d_2$ vanish for every $u$ because
\begin{align}
    \bigl[\mathring{\Pi}^{\,i}_{ab}\mathring{\Pi}_i^{\,ab}\bigr]_{g_u}
    = f(0)^u\, 
       \bigl[\mathring{\Pi}^{\,i}_{ab}\mathring{\Pi}_i^{\,ab}\bigr]_{g_{\rm E}}
       =0 \, , \quad 
W_{ab}{}^{ab}[g_u]
    = f(0)^u \, W_{ab}{}^{ab}[g_{\rm E}]=0 \, .
\end{align}
Since $\partial_u g_u=2\sigma g_u$, \eqref{eq:surface-weyl-anomaly} gives
\begin{align}
\frac{\d}{\d u}\Gamma_{\D}[g_u]
    =-\frac{1}{24\pi}\int_\Sigma \d^2y\,\sqrt{\gamma_u}\,\sigma
\left[bR_\Sigma
        +d_1\mathring{\Pi}^{\,i}_{ab}\mathring{\Pi}_i^{\,ab}
        -d_2 W_{ab}{}^{ab}\right]_{g_u}
      =0 \, .
\end{align}
Integrating over $u$ from $0$ to $1$ gives $\Gamma_{\D}[g_{\rm th}]=\Gamma_{\D}[g_{\rm E}]$. By the definition of $\Gamma_{\D}$, this is equivalent to
\begin{align}
\frac{Z_{\D}[g_{\rm th}]}{Z_0[g_{\rm th}]}
    =\frac{Z_{\D}[g_{\rm E}]}{Z_0[g_{\rm E}]} \, .
\end{align}
Since the partition-function ratio is the same in both metrics, we use $g_{\rm th}$ for the rest of this calculation.

The integral in \eqref{eq:thermal-defect-angular-dependence} probes the spatial geometry near the defect circle. Completing the square in $\d\tau$ in the rescaled metric gives the spatial metric and the connection of the thermal circle fibration~\cite{Banerjee:2012iz,Jensen:2012jh,Benjamin:2023qsc},
\begin{align}\label{eq:thermal-weyl-frame}
\begin{aligned}
    \d s_{\rm th}^2 &= (\d\tau+A)^2+\d s_h^2 \, ,\\
    A &\coloneqq -\frac{\i\omega\cos^2\chi}{f}\,\d\phi_\parallel \, ,\\
\d s_h^2
    &\coloneqq \frac{\d\chi^2+\sin^2\chi\,\d\phi_\perp^2}{f}
       +\frac{\cos^2\chi}{f^2}\,\d\phi_\parallel^2 \, .
\end{aligned}
\end{align}
In the thermal reduced geometry, each thermal circle is represented by a single point. The metric $h$ measures distances in the surviving three-dimensional space after this reduction.

Which local two-derivative terms built from the background fields in \eqref{eq:thermal-weyl-frame} contribute on the defect circle? For a defect invariant under reflection along the circle, the answer in this geometry reduces to two curvature terms,
\begin{align}\label{eq:two-derivative-defect-integral}
    \int_0^{2\pi}\d\phi_\parallel\,\mathcal L_2
    = \int_{S^1_{\D}}\d\ell_h\,
      \bigl[c_R R_h+c_t\operatorname{Ric}_h(t,t)\bigr] \, .
\end{align}
Here $t$ is the unit tangent to the defect circle, $\d\ell_h$ is its line element in $h$, and $c_R$ and $c_t$ are theory-dependent Wilson coefficients. Let $R^i{}_{jkl}[h]$ be the Riemann tensor of $h$ and $R_{ij}[h]\coloneqq R^k{}_{ikj}[h]$ its Ricci tensor. The two curvature scalars in \eqref{eq:two-derivative-defect-integral} are
\begin{align}\label{eq:scalar_quantities}
    R_h \coloneqq h^{ij}R_{ij}[h] \, , \quad 
    \operatorname{Ric}_h(t,t) \coloneqq t^i t^j R_{ij}[h] \, .
\end{align}
The curvature vector $k=\nabla_t t$ and the field strength $F=\d A$ both vanish on the defect circle, so their quadratic products give zero. The scalar terms linear in $\nabla F$ that can survive on the circle are odd under reflection along it. The two-derivative terms are classified in appendix~\ref{app:two-derivative-defect-terms}.

What remains is to evaluate the curvature integral in \eqref{eq:two-derivative-defect-integral} by multiplying the curvature terms by the line element before taking the limit to the defect. Let $\rho$ be the proper normal distance from the defect, with $\rho=0$ on the defect. The spatial metric~\eqref{eq:thermal-weyl-frame} can be written as
\begin{align}
\begin{aligned}
\d s_h^2
= \d\rho^2
       +a_\parallel^2\,\d\phi_\parallel^2
       +a_\perp^2\,\d\phi_\perp^2 \, , \quad 
\d\rho
    \coloneqq \frac{\d\chi}{\sqrt f}\, , \quad 
    a_\parallel \coloneqq \frac{\cos\chi}{f}\, , \quad 
    a_\perp \coloneqq \frac{\sin\chi}{\sqrt f} \, .
\end{aligned}
\end{align}
Primes denote derivatives with respect to $\rho$. The two orbit radii obey the relation
\begin{align}
a_\perp'
    = \sqrt f\,\partial_\chi
\left(\frac{\sin\chi}{\sqrt f}\right)
    = (1-\omega^2)a_\parallel \, .
\end{align}
The three sectional curvatures are
\begin{align}
K_{\rho\parallel}
    =-\frac{a_\parallel''}{a_\parallel}\, , 
\quad
K_{\rho\perp}
    =-\frac{a_\perp''}{a_\perp}\, , 
\quad
K_{\parallel\perp}
    =-\frac{a_\parallel'a_\perp'}{a_\parallel a_\perp} \, .
\end{align}
We also note $K_{\rho\perp}=K_{\parallel\perp}$ since $a_\perp''=(1-\omega^2)a_\parallel'$. The scalar quantities in \eqref{eq:scalar_quantities} can be written in terms of these sectional curvatures as follows:
\begin{align}
\begin{aligned}
R_h
=2\bigl(K_{\rho\parallel}+K_{\rho\perp}
             +K_{\parallel\perp}\bigr) \, , \quad 
    \operatorname{Ric}_h(t,t)
    =K_{\rho\parallel}+K_{\parallel\perp} \, .
\end{aligned}
\end{align}
Combining the curvatures with the line element $\d \ell_h = a_\parallel\,\d\phi_\parallel$, we obtain
\begin{align}
\begin{aligned}
&\int_{S^1_{\D}}\d\ell_h\,
    \bigl[c_R R_h+c_t\operatorname{Ric}_h(t,t)\bigr]
\\
&\quad=-2\pi\lim_{\rho\to0}\left[
(2c_R+c_t)a_\parallel''
+(4c_R+c_t)\frac{a_\parallel'a_\perp'}{a_\perp}
\right]
\\
&\quad=-2\pi(6c_R+2c_t)\,a_\parallel''(0)
\\
&\quad=-2\pi(6c_R+2c_t)
    \left.f\,\partial_\chi^2
    \left(\frac{\cos\chi}{f}\right)\right|_{\chi=0}
\\
&\quad=2\pi(6c_R+2c_t)\,
    \frac{1+\omega^2}{1-\omega^2} \, .
\end{aligned}
\end{align}
In the second equality, we used the expansions $a_\parallel'=a_\parallel''(0)\rho+O(\rho^3)$ and
$a_\perp=\rho+O(\rho^3)$ near the defect, which give $a_\parallel'a_\perp'/a_\perp\to a_\parallel''(0)$. The third equality uses $\left.\partial_\chi f\right|_{\chi=0}=0$. In the last line, we substituted $f(0)=1-\omega^2$ and $\left.\partial_\chi^2 f\right|_{\chi=0}=2\omega^2$. The coefficient in \eqref{eq:thermal-defect-angular-dependence} is therefore $C_{\D}=2\pi(6c_R+2c_t)$, which completes the proof of \eqref{eq:thermal-defect-angular-dependence}.

Interestingly, both curvature terms respond to rotation in the same way. The two independent Wilson coefficients $c_R$ and $c_t$ therefore enter $f_{\D,1}(\omega)$ through a single combination~$C_{\D}$. This common angular dependence allows us to eliminate $C_{\D}$ and extract the Euler anomaly $b$ from the rotating defect partition function.

Near zero rotation, the angular factor in \eqref{eq:thermal-defect-angular-dependence} is $1+2\omega^2+O(\omega^4)$. Since $-b/12$ is independent of $\omega$, differentiating $f_{\D,1}(\omega)$ twice at $\omega=0$ gives
\begin{align}
    C_{\D}=\frac14 f_{\D,1}''(0) \, .
\end{align}
At zero rotation $f_{\D,1}(0)=-b/12+C_{\D}$. Eliminating $C_{\D}$ yields \eqref{eq:intro-b-extraction},
\begin{align}\label{eq:b-extraction}
    b=-12\left[f_{\D,1}(0)-\frac14 f_{\D,1}''(0)\right] \, .
\end{align}
For free-field and holographic tests of \eqref{eq:b-extraction} see subsection~\ref{subsec:anomaly-checks}.

For unitary RG flows between conformal surface defects in a fixed bulk CFT, the $b$-theorem of Jensen and
O'Bannon~\cite[Eq.~(13)]{Jensen:2015swa} gives
\begin{align}\label{eq:defect-b-theorem}
    b_{\rm UV}\geq b_{\rm IR} \, .
\end{align}
If both endpoints preserve reflection along the defect circle and admit a local thermal description at order $\beta$, substituting \eqref{eq:b-extraction} in \eqref{eq:defect-b-theorem} bounds their spectra,
\begin{align}\label{eq:endpoint-spectral-constraint}
    \left[f_{\D,1}(0)-\frac14 f_{\D,1}''(0)\right]_{\rm UV}
\leq
    \left[f_{\D,1}(0)-\frac14 f_{\D,1}''(0)\right]_{\rm IR} \, .
\end{align}
For a fixed UV defect, the $b$-theorem thus constrains the joint spectrum of scaling dimensions and parallel spins at the IR fixed point.

\subsection{Checks of the anomaly extraction formula}
\label{subsec:anomaly-checks}
Here, we test \eqref{eq:b-extraction} on the monodromy defect and a holographic probe brane.

\subsubsection{Monodromy defects}
\label{subsec:monodromy-anomaly-check}
The exact defect partition function \eqref{eq:monodromy-full-character} provides a direct test of \eqref{eq:b-extraction}. We extract~$b$ from its high-temperature expansion and compare the result with the known value~$v^2(1-v)^2/2$ for the regular monodromy defect~\cite[eq.~(3.40)]{Bianchi:2021snj}.

At fixed $|\omega|<1$, the high-temperature expansion of $W_{\D_v}(\beta,\omega)$ obtained from
\eqref{eq:monodromy-full-character} has the coefficient
\begin{align}
f_{\D_v,1}(\omega)
=-\frac{v(1-v)\bigl[1+v(1-v)+\omega^2\bigr]}
            {12(1-\omega^2)} \, .
\end{align}
Substituting this into \eqref{eq:b-extraction} gives
\begin{align}
\begin{aligned}
b
&= -12\left[f_{\D_v,1}(0)
              -\frac14 f_{\D_v,1}''(0)\right]\\
    &= v(1-v)\left[1+v(1-v)-\frac{2+v(1-v)}{2}\right]\\
    &= \frac12 v^2(1-v)^2 \, .
\end{aligned}
\end{align}
This agrees with the surface Euler anomaly of the regular monodromy defect computed by Bianchi et al.~\cite[eq.~(3.40)]{Bianchi:2021snj}.

\subsubsection{Holographic probe brane}
\label{app:holographic-anomaly-check}

We test \eqref{eq:b-extraction} for a surface defect dual to a probe brane~\cite{Jensen:2018rxu}.\footnote{Four-dimensional supersymmetric gauge theories provide explicit half-BPS surface operators~\cite{Gukov:2006jk}. Their holographic realizations include probe branes~\cite{Drukker:2008wr} and fully backreacted geometries~\cite{Gomis:2007fi}. Here we use a constant-tension probe.}  We use the boundary geometry of \eqref{eq:rotating-thermal-metric}, with $\Omega_\parallel=\omega$ and $\Omega_\perp=0$. On each spatial $S^3$, the defect lies on the great circle~$S^1_\D$ at $\chi=0$. Including the Euclidean time circle $\tau\sim\tau+\beta$, the defect wraps the torus
\begin{align}
    \Sigma=S^1_\beta\times S^1_\D \, .
\end{align}

On the gravity side, at high temperature, the bulk saddle is a large, singly rotating Kerr--AdS$_5$ black hole~\cite{Hawking:1998kw,Gibbons:2004ai,Bhattacharyya:2007vs}. Throughout this subsection, we measure bulk lengths in units of the AdS radius $L_{\rm AdS}$. In Boyer--Lindquist coordinates, $a$ is the rotation parameter and $\varrho$ is the bulk radial coordinate. In particular, the outer horizon is at $\varrho=\varrho_+$, and the conformal boundary is at $\varrho\to\infty$. More explicitly, with $t$ the Lorentzian time and $\varphi$ the Boyer--Lindquist azimuth along the parallel rotation, the singly rotating metric is
\begin{align}\label{eq:probe-kerr-ads-metric}
\begin{aligned}
\d s^2
&=-\frac{\Delta_\varrho}{\Sigma_{\rm K}}
        \left(\d t-\frac{a\sin^2\theta}{\Xi}\,\d\varphi\right)^2
      +\frac{\Sigma_{\rm K}}{\Delta_\varrho}\,\d\varrho^2
      +\frac{\Sigma_{\rm K}}{\Delta_\theta}\,\d\theta^2\\
&\quad+\frac{\Delta_\theta\sin^2\theta}{\Sigma_{\rm K}}
        \left(a\,\d t-\frac{\varrho^2+a^2}{\Xi}\,
\d\varphi\right)^2
      +\varrho^2\cos^2\theta\,\d\phi_\perp^2 \, .
\end{aligned}
\end{align}
Here
\begin{align}
    \Sigma_{\rm K}\coloneqq\varrho^2+a^2\cos^2\theta \, ,\quad 
    \Delta_\theta\coloneqq 1-a^2\cos^2\theta \, , \quad 
    \Xi\coloneqq1-a^2 \, ,\quad 
    \Delta_\varrho\coloneqq (\varrho^2+a^2)(1+\varrho^2)-2m \, ,
\end{align}
and the mass parameter $m$ is fixed by $\Delta_\varrho(\varrho_+)=0$. The last term of \eqref{eq:probe-kerr-ads-metric} shows that the transverse circle has radius $\varrho\cos\theta$, with $0\leq\theta\leq\pi/2$. At $\theta=\pi/2$ this circle shrinks, leaving the parallel circle. At the conformal boundary this is the $\chi=0$ circle $S^1_\D$ of \eqref{eq:rotation-sphere-coordinates}. In the Boyer--Lindquist coordinates $(t,\varrho,\theta,\varphi,\phi_\perp)$ of \eqref{eq:probe-kerr-ads-metric}, the brane lies at $\theta=\pi/2$.
The transverse circle collapses there, so all values of $\phi_\perp$ describe the same point at fixed
$(t,\varrho,\varphi)$. Outside the horizon, the worldvolume $\mathcal W$ is parametrized by
\begin{align}\label{eq:probe-brane-embedding}
    \theta\big|_{\mathcal W}=\frac{\pi}{2}\, , \quad 
(t,\varrho,\varphi)\in
    \mathbb{R}\times(\varrho_+,\infty)
    \times(\mathbb{R}/2\pi\mathbb{Z})\, . 
\end{align}
This embedding automatically satisfies the equation of motion for a
constant-tension probe brane. Indeed, consider a transverse rotation by $\pi$: $\phi_\perp\mapsto\phi_\perp+\pi$ with $(t,\varrho,\theta,\varphi)$ fixed. It fixes every point of $\mathcal W$ and reverses every normal vector, so the mean-curvature vector vanishes, as required for a constant-tension brane. To obtain the thermal geometry, we Wick rotate $t=-\i\tau$ and identify $\tau\sim\tau+\beta$ at co-rotating angle $\phi_\parallel=\varphi+(a-\omega)t$. On the AdS boundary cylinder, we use $\varphi+at$ as the angle along the defect circle~\cite[eq.~(3.34)]{Gibbons:2004ai}. The inverse temperature fixed by horizon regularity and the
horizon angular velocity measured with respect to this angle are~\cite[eqs.~(3.4)--(3.5)]{Gibbons:2004ai}
\begin{align}\label{eq:probe-kerr-ads-potentials}
\beta = \frac{2\pi(\varrho_+^2+a^2)}
                   {\varrho_+(1+2\varrho_+^2+a^2)} \, , \quad 
    \omega = \frac{a(1+\varrho_+^2)}{\varrho_+^2+a^2} \, .
\end{align}

Removing the cutoff at $\varrho=\varrho_c$ gives the boundary metric \eqref{eq:rotating-thermal-metric} in suitable coordinates up to a Weyl factor. Only $\theta$ enters this factor~\cite[eq.~(3.35)]{Gibbons:2004ai}, and we normalize it to one at $\theta=\pi/2$. The Weyl variation \eqref{eq:surface-weyl-anomaly} of $\Gamma_{\D}$ has support only on the defect $\Sigma$, so either metric gives the same $\log(Z_{\D}/Z_0)$.

In the saddle-point approximation to AdS/CFT, the logarithm of a path-integral partition function equals minus the renormalized Euclidean action on shell~\cite{Gubser:1998bc,Witten:1998qj,Witten:1998zw}. We use the same Kerr--AdS gravitational action $I_{\rm grav}^{\rm ren}$ in both ensembles at leading probe order. The saddle with the defect has the additional renormalized worldvolume action $I_{\rm br}^{\rm ren}$~\cite[appendix~C]{Jensen:2018rxu}. Taking the logarithm of the ratio of partition functions gives
\begin{align}
\log\frac{Z_{\D}}{Z_0}
\simeq
\log\frac{\exp[-I_{\rm grav}^{\rm ren}-I_{\rm br}^{\rm ren}]}
{\exp[-I_{\rm grav}^{\rm ren}]}
    =-I_{\rm br}^{\rm ren} \, .
\end{align}
In this expression $Z_{\D}=Z_{\D}(\beta,\omega)$ and $Z_0=Z_0(\beta,\omega)$ denote the path integrals with and without the defect, respectively. 

We next evaluate the renormalized brane action $I_{\rm br}^{\rm ren}$ for the embedding \eqref{eq:probe-brane-embedding}. We impose a radial cutoff at $\varrho=\varrho_c$. Let $\gamma_{\rm br}$ denote the induced Euclidean brane metric. At fixed $\varrho_c$, the coordinates along the cutoff surface
are $\tau$ and $\phi_\parallel$, with periods $\beta$ and $2\pi$, respectively. The surface is therefore a torus. Its metric $h_c$ measures distances along this surface. For a brane of constant tension $T_{\rm br}$, the action consists of a volume term and an area counterterm. Performing the integrals over $\tau$ and $\phi_\parallel$ gives $2\pi\beta$ and leaves a radial integral in the renormalized action,
\begin{align}\label{eq:renormalized-I}
I_{\rm br}^{\rm ren}
=2\pi\beta L_{\rm AdS}^3 T_{\rm br}
\lim_{\varrho_c\to\infty}
\left[
\int_{\varrho_+}^{\varrho_c}
        \d\varrho\,\sqrt{\det\gamma_{\rm br}}
-\frac12\sqrt{\det h_c}
    \right] \, , 
\end{align}
where the area counterterm cancels the divergence of the regulated brane volume. For this leading worldvolume counterterm~\cite{Karch:2005ms} we have used the normalization of~\cite[eq.~(E4)]{Zhou:2026rph}.

To evaluate the volume we need the induced metric. Restricting to $\theta=\pi/2$ in \eqref{eq:probe-kerr-ads-metric} gives it in Lorentzian signature,
\begin{align}
\begin{aligned}
\d s_{\rm br,L}^2
     =\frac{\varrho^2}{\Delta_\varrho}\,\d\varrho^2
-\frac{\Delta_\varrho}{\varrho^2}
        \left(\d t-\frac{a}{\Xi}\,\d\varphi\right)^2
+\frac{1}{\varrho^2}
        \left(a\,\d t-\frac{\varrho^2+a^2}{\Xi}\,
        \d\varphi\right)^2 \, .
\end{aligned}
\end{align}
After Wick rotation, the $(\tau,\phi_\parallel)$ block of the induced metric has determinant $\Delta_\varrho/\Xi^2$. This gives
\begin{align}
\sqrt{\det\gamma_{\rm br}}
=\sqrt{\frac{\varrho^2}{\Delta_\varrho}
\frac{\Delta_\varrho}{\Xi^2}}
     =\frac{\varrho}{\Xi} \, ,\quad 
\sqrt{\det h_c}
=\left.\sqrt{\frac{\Delta_\varrho}{\Xi^2}}
      \right|_{\varrho=\varrho_c}
     =\frac{\sqrt{\Delta_\varrho(\varrho_c)}}{\Xi} \, .
\end{align}
Substituting these expressions into \eqref{eq:renormalized-I} gives\footnote{The coefficient $-1/2$ in \eqref{eq:renormalized-I} is fixed by requiring that the quadratic term in $\varrho_c$ should cancel.}
\begin{align}\label{eq:probe-brane-action-ren}
\begin{aligned}
I_{\rm br}^{\rm ren}
&=\frac{\pi\beta L_{\rm AdS}^3 T_{\rm br}}{\Xi}
\lim_{\varrho_c\to\infty}
\left[\varrho_c^2-\varrho_+^2
-\sqrt{\Delta_\varrho(\varrho_c)}\right]
\\
&=-\frac{\pi\beta L_{\rm AdS}^3 T_{\rm br}}{\Xi}
      \left(\varrho_+^2+\frac{1+a^2}{2}\right) \, .
\end{aligned}
\end{align}

The area counterterm in \eqref{eq:renormalized-I} was evaluated with the metric which is induced at the radial cutoff. We need its finite part here and in the vacuum calculation below. To make the subtraction, take $I_{\rm br,vac}^{\rm ren}$ to be the renormalized Euclidean action of the probe evaluated on shell in pure global AdS ($m=0$).\footnote{In making this choice we keep the boundary metric of the black-hole solution, including the same Euclidean time period and angular identification.} There is no vacuum angular momentum, and the Euclidean action of the probe is then $\beta\Delta E_{\rm vac}$ to the order we are working. This identifies the vacuum term in
\begin{align}
W_{\D}(\beta,\omega)
=-I_{\rm br}^{\rm ren}+I_{\rm br,vac}^{\rm ren} \, .
\end{align}
The vacuum cutoff circle has global AdS radius $u_c$, with $u_c^2=(\varrho_c^2+a^2)/\Xi$ fixed by the $\d\varphi^2$ coefficient in the induced metric. The area subtraction in \eqref{eq:renormalized-I} then gives
\begin{align}\label{eq:probe-vacuum-subtraction}
I_{\rm br,vac}^{\rm ren}
= \pi\beta L_{\rm AdS}^3T_{\rm br}
\lim_{u_c\to\infty}\!
\left(u_c^2-u_c\sqrt{1+u_c^2}\right)
= -\frac{\pi\beta L_{\rm AdS}^3T_{\rm br}}{2} \, .
\end{align}
A finite local counterterm depends only on the boundary sources. These sources agree for the two actions, so the counterterm cancels in their difference. This gives the vacuum normalization in \eqref{eq:defect-character-vacuum-shift} in any common subtraction scheme. Taking the vacuum action from \eqref{eq:probe-vacuum-subtraction} and the black-hole action from
\eqref{eq:probe-brane-action-ren}, we obtain
\begin{align}\label{eq:probe-brane-character}
W_{\D}(\beta,\omega)
=\frac{\pi\beta L_{\rm AdS}^3T_{\rm br}}{\Xi}
      \bigl(\varrho_+^2+a^2\bigr) \, .
\end{align}
We take the high-temperature limit $\beta\to0$ on the large black-hole branch at fixed boundary angular velocity $|\omega|<1$. Using \eqref{eq:probe-kerr-ads-potentials}, we expand \eqref{eq:probe-brane-character} as
\begin{align}
W_{\D}(\beta,\omega)
=\frac{\pi L_{\rm AdS}^3T_{\rm br}}{1-\omega^2}
\left(\frac{\pi^2}{\beta}-\beta\right)
      +O(\beta^3) \, .
\end{align}
Reading off the term linear in $\beta$, we obtain
\begin{align}
f_{\D,1}(\omega)
    =-\frac{\pi L_{\rm AdS}^3T_{\rm br}}{1-\omega^2} \, .
\end{align}
Plugging this into the right-hand side of \eqref{eq:b-extraction} gives
\begin{align}
\begin{aligned}
-12\left[f_{\D,1}(0)-\frac14 f_{\D,1}''(0)\right]
&=-12\left[
-\pi L_{\rm AdS}^3T_{\rm br}
-\frac14\left(-2\pi L_{\rm AdS}^3T_{\rm br}\right)
        \right] \\
    &=6\pi L_{\rm AdS}^3T_{\rm br} \, .
\end{aligned}
\end{align}
This value agrees with the known value of $b$ for the probe brane~\cite[table~I]{Jensen:2018rxu}.

\section{Conclusions and open questions}

In this paper, we studied the defect partition function and extracted information about defect dynamics from its spectral content. For a free complex scalar with a regular monodromy defect, the transverse light-cone pole in $\log\mathcal Z_{\D_v}$ has a defect-independent residue at every temperature. For a general surface defect satisfying the assumptions of section~\ref{sec:semiclassical_dynamics_defect-character}, the ambient pressure fixes the transverse pole in the leading high-temperature term of $\log\mathcal Z_{\D}$. Hydrodynamics locates the source of the leading pole near the great circle farthest from the defect, where the ambient fluid approaches the speed of light.
In the double light-cone limit, the leading hydrostatic saddle reveals a semiclassical regime of the defect spectrum. Both spins grow with vanishing relative fluctuations, and typical states satisfy
$\widehat\Delta\simeq J_\parallel+J_\perp$. To this order, both the mean spin difference at equal angular velocities and the leading defect correction to the entropy at fixed scaling dimension and spins are determined by the same defect pressure coefficient $c_{\D,\rm th}$.

In addition, we extracted the surface Euler anomaly from the high-temperature expansion of the partition function. The reaction to parallel rotation fixes the thermal component at the order of $\beta$, which allows $b$ to be isolated by means of \eqref{eq:b-extraction}. This spectral formula replicates the known anomaly in the monodromy and holographic probe-brane cases. For defect flows whose endpoints satisfy this spectral formula, \eqref{eq:endpoint-spectral-constraint} relates $b_{\rm UV}\geq b_{\rm IR}$ to the UV and IR rotating partition functions.

We close with several open questions.

\begin{itemize}
\item When a surface defect breaks a continuous global symmetry $G$ to $H$, its orientations form a family of conformal defects parametrized by $G/H$.\footnote{Here the choice of surface defect specifies the broken generators. Spontaneous breaking by degrees of freedom on a surface poses a separate infrared question~\cite{Cuomo:2023qvp}.} The two-point functions of the tilt operators, which generate changes in the defect orientation, determine the metric on this family~\cite{Drukker:2022pxk}. We can allow the orientation to vary along the Euclidean time circle, in the same way as the defect coupling varies in appendix~\ref{app:thermal-trace-bound}. In the flat-space vacuum limit, the tilt correlator of a surface defect given by $|x|^{-4}$ yields a $q^2\log q^2$ term in the quadratic response~\cite{Drukker:2025dfm}. Can we find the metric on $G/H$ by means of a spectral representation of this response?
\item Recently, Komargodski, Miscioscia and Popov showed that the mixed $1/(\varepsilon\eta)$ pole in $\log\mathcal{Z}_0$ (in the absence of a defect) has a geometric origin. In the double light-cone limit, the effective spatial volume of the pp-wave grows as $1/(\varepsilon\eta)$, and the bulk free energy is proportional to this volume~\cite{Komargodski:2026ain}.\footnote{Null Wilson lines on a pp-wave connect this geometry to the cusp anomalous dimension~\cite{Kruczenski:2008bs}. More recently, thermal one-point functions on the pp-wave were related to three-point coefficients of two large-spin operators and a light operator~\cite{Miscioscia:2026bvl}.} Does the parallel pole in $\log(\mathcal{Z}_{\D}/\mathcal{Z}_0)$ likewise come
from a free energy proportional to the length of the defect on the pp-wave?
\item The surface defect wraps both the thermal circle and a spatial circle. This suggests another quantization in which the spatial defect circle serves as Euclidean time and the original thermal circle becomes spatial. In two dimensions, exchanging the two cycles of the torus relates the high-temperature partition function to the vacuum contribution in the other quantization, giving Cardy's formula~\cite{Cardy:1986ie}. In higher dimensions, a related
exchange of circles connects high-temperature coefficients on the sphere to vacuum energies on a different spatial
geometry~\cite{Allameh:2024qqp}.\footnote{Cycle exchange has also been explored on higher-dimensional tori~\cite{Shaghoulian:2015kta} and on circle-fibered spaces~\cite{Shaghoulian:2016gol}.} Can low-energy data from quantizing along the defect circle likewise tell us how the density of defect operators grows at large scaling dimension?
\item If the surface defect preserves a bulk $\U(1)$ symmetry, we can add a chemical potential for its charge to the rotating ensemble. In the normal phase the pressure takes the form $p=T_{\rm loc}^4 f(\mu_{\rm loc}/T_{\rm loc})$, where $\mu_{\rm loc}$ is the local chemical potential and $f$ depends on the CFT~\cite{Bhattacharyya:2007vs}. When this symmetry breaks spontaneously in the bulk, the pressure at finite temperature also depends on how fast the superfluid moves relative to the normal component~\cite{Bhattacharyya:2012xi}. At large charge, vortices can carry angular momentum in four-dimensional conformal superfluids~\cite{Cuomo:2019ejv}. What can the light-cone limits of the defect partition function tell us about a rotating superfluid?
\end{itemize}

\vspace{2mm}
\subsubsection*{{\Large Acknowledgements}}
We thank Satoshi Yamaguchi for useful discussions. Discussions during the YITP workshop ``Strings and Fields 2026'' (YITP-W-26-08), where a part of this paper was presented by S.S., were very useful for this work, and we thank the organizers and participants for stimulating discussions.
The work by Y.N. is supported in part by JSPS KAKENHI Grant Numbers 21K03581 and 26K00699.
\vspace{5mm}

\subsubsection*{{\Large AI Usage}}
We used ChatGPT 6 Astra, ChatGPT 6.1 Sol, and ChatGPT 6.2 Astra to help draft and proofread the manuscript, prepare figures, search the literature, standardize notation, and cross-check calculations. The human authors conceived all ideas presented in this paper and first performed all the calculations supporting the main results, which were subsequently cross-checked using these AI models.

\appendix

\section{Two-derivative terms on the spatial defect circle}
\label{app:two-derivative-defect-terms}

In this appendix, we classify the two-derivative terms on the defect circle.
The curvature vector $k$ of the defect circle and the field strength $F$ each carry one derivative. At two derivatives, they allow quadratic terms such as $k_i k^i$, $F_{ij}F^{ij}$, and $t^i t^j F_{ik}F_j{}^k$, as well as terms with one additional derivative.

From \eqref{eq:thermal-weyl-frame},
\begin{align}
k^i
=-\frac12 h^{ij}\partial_j\log h_{\phi_\parallel\phi_\parallel} \, , \quad 
    F =\frac{\i\omega}{f^2}\,
         \d(\sin^2\chi)\wedge\d\phi_\parallel\, .
\end{align}
In the regular normal coordinates of \eqref{eq:rotation-sphere-coordinates}, $\sin^2\chi=(y^1)^2+(y^2)^2$ and $h_{\phi_\parallel\phi_\parallel}$ is a smooth function of $\sin^2\chi$. Thus $k=F=0$ at $y=0$. Since $k$ vanishes along the entire circle, so does its tangential derivative.

In the preceding paragraph, we evaluated $F$ on the defect. We now consider how $F$ changes as we move a small distance away from the defect in a normal direction. The indices $m,n=1,2$ label the normal coordinates $y^1,y^2$. Substituting $\d(\sin^2\chi)=2y^n\d y^n$ into the expression for $F$ gives
\begin{align}
    F_{n\phi_\parallel}=\frac{2\i\omega}{f^2}y^n \, .
\end{align}
Because $F=0$ on the defect, the connection terms in the covariant derivative of $F$ disappear on the defect. Consequently, the covariant derivative of $F$ reduces to the ordinary derivative of its components on the defect,
\begin{align}
    \left.\nabla_m F_{n\phi_\parallel}\right|_{y=0}
    =\left.\partial_{y^m}F_{n\phi_\parallel}\right|_{y=0}
    =\frac{2\i\omega}{f(0)^2}\delta_{mn} \, .
\end{align}
If we differentiate $1/f^2$, we obtain a term that is proportional to $y^n$, which vanishes when $y=0$. The remaining term comes from $\partial_{y^m}y^n=\delta_{mn}$.

To obtain a scalar quantity, we contract the two normal indices with each other and the remaining tangential index with $t$. Along the defect, we have $h^{mn}=f(0)\delta^{mn}$ and $t^{\phi_\parallel}=f(0)$, where $t$ points in the direction of growing $\phi_\parallel$. Therefore
\begin{align}
    \left.t^j\nabla^i F_{ij}\right|_{y=0}
    = f(0)\,[f(0)\delta^{mn}]\,
      \frac{2\i\omega}{f(0)^2}\delta_{mn}
    = 4\i\omega \, .
\end{align}
The factor $4$ comes from $\delta^{mn}\delta_{mn}=2$, the number of normal directions. By \eqref{eq:thermal-weyl-frame}, reflection along the circle sends $\omega\mapsto-\omega$, and so this scalar is odd under reflection. Thus, its Wilson coefficient vanishes in the reflection-invariant thermal effective action.

Only the terms that are linear in the Riemann tensor of $h$ survive. This tensor is determined by the Ricci tensor in three dimensions. Its scalar contractions with the metric and the tangent projector give $R_h$ and $\operatorname{Ric}_h(t,t)$, respectively, as in \eqref{eq:two-derivative-defect-integral}.

\section{Thermal trace derivation of the defect $b$-theorem}
\label{app:thermal-trace-bound}

A coupling changing with Euclidean time enters the trace through an ordered product. We prescribe the coupling on the defect with an external dilaton $\varphi(t)$ on the thermal circle. For a time-reflection symmetric profile the trace of the ordered product is bounded in terms of ordinary thermal traces, each taken at a constant defect coupling. This is the form of H\"older's inequality we need. Our interest is in the vacuum limit, where to second order a slowly varying source probes the two-point function in the defect $b$-theorem sum rule of Jensen and O'Bannon~\cite{Jensen:2015swa}.

We work in a unitary theory in flat space. The conformal defect $\Sigma$ occupies a two-dimensional plane. We allow the defect couplings to run and keep the bulk CFT fixed throughout.\footnote{The inequality for $b$ can fail for a nontrivial bulk flow~\cite{Shachar:2024ubf}.} Choose a Hermitian scalar operator $\widehat{\mathcal O}$ on the UV defect with $\widehat\Delta<2$. Adding its integral to the action gives
\begin{align}
S_{\rm UV}\ \longrightarrow\
S_{\rm UV}+g\int_\Sigma \d t\,\d x\,\widehat{\mathcal O}(t,x)
\, ,
\end{align}
Here $t$ is Euclidean time and $x$ is the spatial coordinate on the defect. We take $g$ real and assume a conformal defect in the infrared. From the UV point of view, an energy $E$ enters through the dimensionless combination $|g|/E^{2-\widehat\Delta}$. Its growth as $E$ is lowered singles out the characteristic energy $M_g\coloneqq |g|^{1/(2-\widehat\Delta)}$ of the deformation. To probe a slow change in this energy we use a dimensionless dilaton $\varphi(t)$, homogeneous along $x$. In the deformed action we make the substitution~\cite{Jensen:2015swa}
\begin{align}
g(t)=g\,e^{-(2-\widehat\Delta)\varphi(t)} \, ,
\quad
|g(t)|^{1/(2-\widehat\Delta)}=M_g\,e^{-\varphi(t)} \, .
\end{align}
We will be interested in a slowly varying $\varphi(t)$.

We can read off $b_{\rm UV}-b_{\rm IR}$ from the response because the coupling carries Weyl weight. Rescaling lengths by $e^\sigma$ and shifting $\varphi\to\varphi+\sigma$ gives $M_g e^{-\varphi}$ the transformation law of an inverse length. The Weyl anomaly in the UV must then be matched in the infrared theory. Its conformal defect supplies $b_{\rm IR}$ in the Euler term of \eqref{eq:surface-weyl-anomaly}. Consequently the action for $\varphi$ accounts for $b_{\rm UV}-b_{\rm IR}$. This is the defect dilaton matching condition~\cite{Schwimmer:2010za,Komargodski:2011vj,Jensen:2015swa}.

Assume that the IR defect fields give a long-distance quadratic response which is smaller than order $q^2$ as the dilaton frequency $q$ goes to zero. At order $q^2$ only a local $(\partial_t\varphi)^2$ term remains. Anomaly matching fixes its coefficient~\cite[eq.~(11)]{Jensen:2015swa},
\begin{align}\label{eq:defect-flow-wz}
S_{\rm WZ}[\varphi]\big|_{\rm flat}
= \frac{b_{\rm UV}-b_{\rm IR}}{24\pi}
\int_\Sigma \d t\,\d x\,(\partial_t\varphi)^2 \, .
\end{align}
A local counterterm proportional to $\int_\Sigma\d t\,\d x\,(\partial_t\varphi)^2$ cannot shift this coefficient. Since $\varphi$ enters only through $g(t)$, such a counterterm would come with a coefficient of order $(|g|/\Lambda^{2-\widehat\Delta})^k$ with $k\geq1$, where $\Lambda$ is the UV cutoff. For $\widehat\Delta<2$ it vanishes as $\Lambda\to\infty$. We can probe the sign of this coefficient by comparing thermal traces. Let $B$ be the Euclidean time period and let $\varphi(t)$ be a smooth real dilaton satisfying $\varphi(B-t)=\varphi(t)$. The traces obey the inequality
\begin{align}\label{eq:defect-flow-trace-bound}
\mathcal I_B[\varphi]
\coloneqq
\frac{1}{B}\int_0^B \d t\,\log Z_B\bigl(\varphi(t)\bigr)
-\log Z_B[\varphi]
\geq 0 \, .
\end{align}
To explain the two terms in the middle expression, choose a time $t_0$ on the Euclidean time circle and let $u=\varphi(t_0)$ be the value of the external field at that time. For the first term in~\eqref{eq:defect-flow-trace-bound}, we hold the field at this value for the entire period $B$. The defect coupling is then $g\,e^{-(2-\widehat\Delta)u}$. We denote the Hamiltonian of the coupled bulk--defect system at this fixed coupling by $H(u)$, so that
\begin{align}
Z_B(u)\coloneqq \Tr\,e^{-B H(u)} \, .
\end{align}
We repeat this calculation for each choice of $t_0$ and average the resulting log partition functions.

In the second term, the field $\varphi(t)$ varies with Euclidean time. The Hamiltonian at time $t$ is $H(\varphi(t))$, and the corresponding trace is
\begin{align}
Z_B[\varphi]\coloneqq
\Tr\, \mathcal T\exp\!\left[
-\int_0^B \d t\,H\bigl(\varphi(t)\bigr)\right] \, .
\end{align}
Here $\mathcal T$ orders the evolution operators in Euclidean time. We use the same UV regulator for both traces.

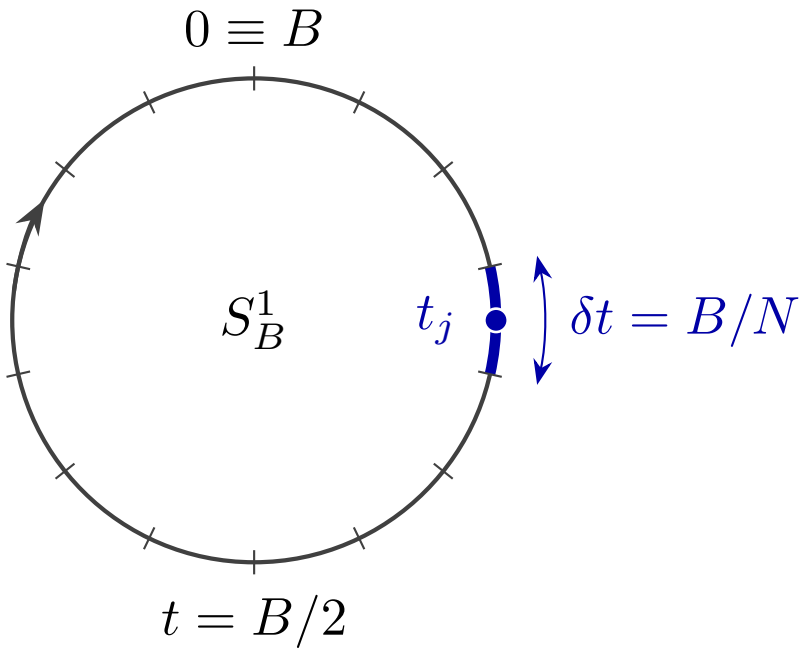
\begin{figure}[tb]
\centering
\def\Nslices{14}
\begin{tikzpicture}[font=\small,>=Stealth]
\pgfmathsetmacro{\sliceangle}{360/\Nslices}
\pgfmathtruncatemacro{\markedinterval}{ceil(\Nslices/4)}
\pgfmathsetmacro{\arcstart}{90-(\markedinterval-1)*\sliceangle}
\pgfmathsetmacro{\arcend}{\arcstart-\sliceangle}
\pgfmathsetmacro{\arcmid}{(\arcstart+\arcend)/2}
\colorlet{intervalblue}{blue!65!black}

    \draw[black!75,line width=.8pt] (0,0) circle[radius=1.6cm];
    \draw[intervalblue,line width=2pt] (\arcstart:1.6)
        arc[start angle=\arcstart,end angle=\arcend,radius=1.6cm];
    \foreach \k in {1,...,\Nslices}{
        \draw[black!75] ({90-\k*\sliceangle}:1.52)
                     -- ({90-\k*\sliceangle}:1.68);
    }
    \draw[black!75,->,line width=.8pt] (173:1.6)
        arc[start angle=173,end angle=150,radius=1.6cm];
    \node[above] at (90:1.68) {$0\equiv B$};
    \node[below] at (-90:1.68) {$t=B/2$};
    \node at (0,0) {$S^1_B$};

    \filldraw[fill=intervalblue,draw=white,line width=.5pt]
        (\arcmid:1.6) circle[radius=2.2pt];
    \node[intervalblue,anchor=east] at (\arcmid:1.48) {$t_j$};
    \draw[intervalblue,<->] (\arcstart:1.92)
        arc[start angle=\arcstart,end angle=\arcend,radius=1.92cm];
    \node[intervalblue,right] at (\arcmid:1.95) {$\delta t=B/N$};
\end{tikzpicture}
\caption{The Euclidean time circle of period $B$, shown for $N=\Nslices$.}
\label{fig:euclidean-time-slices}

\end{figure}

To prove \eqref{eq:defect-flow-trace-bound}, we work at finite spatial volume and divide the Euclidean time circle into an even number $N$ of intervals of length $\delta t \coloneqq B/N$. Let $t_j$ be the midpoint of interval~$j$ and write $U_j\coloneqq e^{-\delta t\,H(\varphi(t_j))}$. See also figure~\ref{fig:euclidean-time-slices}. In terms of these quantities, $Z_B[\varphi]$ can be expressed as
\begin{align}
Z_B[\varphi]=\lim_{N\to\infty}\Tr(U_N\cdots U_1) \, .
\end{align}
Time reflection gives $U_{N+1-j}=U_j$. Since each $U_j$ is self-adjoint, the ordered product is $X^\dagger X$, with $X=U_{N/2}\cdots U_1$, and its trace is positive. H\"older's inequality then gives
\begin{align}
\Tr(U_N\cdots U_1)
\leq \prod_{j=1}^N \bigl(\Tr U_j^N\bigr)^{1/N}
= \prod_{j=1}^N Z_B\bigl(\varphi(t_j)\bigr)^{1/N} \, .
\end{align}
As just noted, $\Tr(U_N\cdots U_1)=\Tr(X^\dagger X)>0$ by reflection. The traces $Z_B(\varphi(t_j))$ on the right are positive as well. Taking logs, we have
\begin{align}
\begin{aligned}
\log\Tr(U_N\cdots U_1)
&\leq \log\!\left[\prod_{j=1}^N
Z_B\bigl(\varphi(t_j)\bigr)^{1/N}\right] \\
&= \frac{1}{B}\sum_{j=1}^N \delta t\, 
\log Z_B\bigl(\varphi(t_j)\bigr) \, .
\end{aligned}
\end{align}
As $N\to\infty$ at fixed $B$, the product on the left reconstructs the time ordering in $Z_B[\varphi]$. The logarithm thus tends to $\log Z_B[\varphi]$. The point $t_j$ was chosen in the middle of interval $j$, so the sum on the right tends to the integral
\begin{align}
\log Z_B[\varphi]
\leq \frac{1}{B}\int_0^B \d t\,\log Z_B\bigl(\varphi(t)\bigr) \, .
\end{align}
This is the desired trace inequality after transposing $\log Z_B[\varphi]$, as in \eqref{eq:defect-flow-trace-bound}.

To use this result for $b_{\rm UV}-b_{\rm IR}$, choose a single Fourier mode,
\begin{align}
\varphi_a(t)=a\cos(qt)\, , \quad qB=2\pi n \, , \quad n=1,2,\cdots \, .
\end{align}
We have $\varphi_a(B-t)=\varphi_a(t)$ for either sign of $a$.
$\mathcal I_B[\varphi_a]$ has a minimum at $a=0$ and the coefficient of $a^2$ is nonnegative.

Local terms that contain no derivatives of $\varphi$ contribute equally to $\log Z_B[\varphi_a]$ and to the time average of $\log Z_B(\varphi_a(t_0))$, so they cancel in $\mathcal I_B[\varphi_a]$. In contrast, local terms involving derivatives of $\varphi$ vanish in each fixed-dilaton trace, since the dilaton is held at $\varphi_a(t_0)$ for the entire period. In the time-dependent trace, $\partial_t\varphi_a(t)=-aq\sin(qt)$. Writing the effective action as $-\log Z_B$, we obtain the Wess--Zumino contribution to \eqref{eq:defect-flow-trace-bound},
\begin{align}\label{eq:IB-WZ}
\left.\mathcal I_B[\varphi_a]\right|_{\rm WZ}
= S_{\rm WZ}[\varphi_a]
-\frac{1}{B}\int_0^B \d t_0\,
\underbrace{S_{\rm WZ}\bigl[\varphi(t)\equiv\varphi_a(t_0)\bigr]}_{0}
= S_{\rm WZ}[\varphi_a] \, .
\end{align}
Let $L$ be the spatial length of the defect. Substituting the cosine profile into \eqref{eq:defect-flow-wz} gives the Wess--Zumino contribution per unit defect area,
\begin{align}\label{Swz-frequency-expansion}
\frac{S_{\rm WZ}[\varphi_a]}{BL}
= \frac{b_{\rm UV}-b_{\rm IR}}{24\pi}\,
\frac{a^2q^2}{B}\int_0^B \d t\,\sin^2(qt)
= \frac{b_{\rm UV}-b_{\rm IR}}{48\pi}\,a^2q^2 \, .
\end{align}
Here $qB=2\pi n$, so $\sin^2(qt)$ averages to $1/2$ over the time circle.

From $\mathcal I_B[0]=0$ and \eqref{eq:defect-flow-trace-bound} we know that the coefficient of $a^2$ in $\mathcal I_B[\varphi_a]/(BL)$ is nonnegative. For the vacuum limit we send $B=2\pi n/q$ and the spatial volume to infinity with $q>0$ fixed. By \eqref{eq:IB-WZ}, the coefficient of $a^2q^2$ in \eqref{Swz-frequency-expansion} is also its coefficient in
$\mathcal I_B[\varphi_a]/(BL)$. Our assumption on the IR defect fields makes the rest of the $a^2$ coefficient $o(q^2)$ as $q\to0$. We conclude that
\begin{align}
0 \leq \lim_{\rm vac}\frac{1}{2BL}
\left.\frac{\partial^2}{\partial a^2}
\mathcal I_B[\varphi_a]\right|_{a=0}
= \frac{b_{\rm UV}-b_{\rm IR}}{48\pi}\,q^2+o(q^2) \, .
\end{align}
Here $\lim_{\rm vac}$ denotes the vacuum limit at fixed $q$ described above. Dividing by $q^2$ and taking $q\to0^+$ recovers $b_{\rm UV}\geq b_{\rm IR}$ under the stated IR assumption. At quadratic order in the dilaton profile $\varphi(t)$, the trace bound probes the two-point function of the defect operator conjugate to $\varphi$.\footnote{Jensen and O'Bannon use reflection positivity of this same correlator to show that the integral in their sum rule is nonnegative~\cite[eqs.~(12)--(13)]{Jensen:2015swa}.}

\bibliographystyle{JHEP}
\bibliography{draft/refs}

\end{document}